\documentclass[structabstract]{aa}  %
\usepackage{graphicx}
\usepackage{xcolor}
\usepackage{soul}
\usepackage{hyperref}
\hypersetup{
    colorlinks = true,
    citecolor ={blue}
}

\usepackage{subfigure}
 
\usepackage{txfonts}
\usepackage{natbib}
\bibpunct{(}{)}{;}{a}{}{,} 
\begin{document}  


\title{Ultramassive white dwarf models  for asteroseismology}

\author{Francisco C. De Ger\'onimo\inst{1,2},
        Alejandro H. C\'orsico\inst{1,2},
        Pilar Gil Pons\inst{3,4},
        Leandro G. Althaus\inst{3},
        Murat Uzundag\inst{5},
        Santiago Torres \inst{3,4},
        Alberto Rebassa-Mansergas \inst{3,4},
                \and
        Mar\'ia E. Camisassa\inst{3}
}  
\offprints{degeronimofrancisco@gmail.com} 

\institute{$^1$ Grupo  de Evoluci\'on  Estelar y  Pulsaciones,  Facultad de 
           Ciencias Astron\'omicas  y Geof\'{\i}sicas, Universidad
           Nacional de La Plata, Paseo del Bosque s/n, (1900) La
           Plata, Argentina\\   
           $^{2}$ Instituto de Astrof\'{\i}sica
           La Plata, CONICET-UNLP, Paseo  del Bosque s/n, (1900) La
           Plata,
           Argentina\\
           $^3$ Departament de F\'\i sica, 
           Universitat Polit\`ecnica de Catalunya, 
           c/Esteve Terrades 5, 
           08860 Castelldefels, 
           Spain\\   
           $^4$ Institut d'Estudis Espacials de Catalunya, c/ Esteve Terradas, 1, Edifici RDIT, Campus PMT-UPC, 08860 Castelldefels, Spain \\
           $^5$ Institute of Astronomy, KU Leuven, Celestijnenlaan 200D, 3001, Leuven, Belgium\\
           \email{degeronimofrancisco@gmail.com}}
\date{Received, }  

\abstract
{The composition of ultra-massive white dwarfs (UMWD, $M_{\rm WD}>1.05M_{\odot}$) has been subject of debate in recent years. These objects can emerge from distinct progenitor channels, leading to cores composed of either oxygen-neon (ONe), carbon-oxygen (CO), or even a hybrid carbon-oxygen-neon (CONe) composition. By means of asteroseismology, it would be possible to discern the internal composition of pulsating white dwarfs, thus differentiating their origins. Therefore, the development of an extended range of robust numerical models with up-to-date input physics that encompass the possible interior compositions is essential to disentangle their chemical structure and, in consequence, its diverse evolutionary pathways and origins.}
{ We present two extended grids of fully evolutionary UMWD models designed for asteroseismic studies. Our goal is to provide a theoretical framework to characterize the growing population of ultra-massive ZZ Ceti stars identified primarly through dedicated ground-based photometric campaigns. 
Because these intrinsically faint objects are challenging targets for space-based missions such as \textit{TESS}, high-speed ground-based observations 
including Gran Telescopio Canarias (GTC), Apache Point Observatory (APO), and Southern Astrophysical Research (SOAR), using instruments such as HiPERCAM and ULTRACAM, are essential for discovering and characterizing their pulsations.
 We focus on disentangling the differences between ONe and CO core compositions.}
{We computed evolutionary sequences for stellar masses between $1.05\lesssim M_{\rm WD}/M_{\odot}\lesssim 1.29$ and total hydrogen content in the range $10^{-11}\lesssim M_{\rm H}/M_{\rm WD}\lesssim 10^{-6}$,  for both CO- and ONe-core compositions using the LPCODE stellar evolutionary code, incorporating a self-consistent treatment of crucial physical processes such as time-dependent element diffusion and 
phase separation during core crystallization.} 
{The different evolutionary histories of CO- and ONe-core models lead to substantially different crystallization degrees within the ZZ Ceti instability strip, particularly at the blue edge of the ZZ Ceti instability strip, a $1.13 M_{\odot}$ ONe-core model is already $\approx 86\%$ crystallized, whereas a $1.14 M_{\odot}$ CO-core model is only $\approx 43\%$ solid. In the lower-mass range of UMWDs, these distinct crystallization degrees and chemical stratifications produce identifiable variations in the period and period-spacing distributions that could help to discern the internal composition. In the high-mass range, both core types reach high crystallization levels ($>90\%$), making them seismically more difficult to distinguish. }
{These updated models provide a substantial improvement over existing ones, offering a denser and updated grid of in the case of the ONe-core composition and a completely new grid for CO-core compositions, resulting from a rotating progenitor scenario. These models are necessary to investigate the nature of the ultra-massive WD origins and the physics of matter under extreme densities. Our results highlight that asteroseismology remains the most powerful tool for probing the internal composition of these stars.}

  \authorrunning{De Ger\'onimo et al.}
  \titlerunning{Ultramassive white dwarf models for asteroseismology}
  \maketitle
   
\section{Introduction}  
\label{intro}  

The internal structure of stars can be investigated through their pulsational behavior \citep{1980tsp..book.....C, 1989nos..book.....U, 2015pust.book.....C}. This principle underlies the technique of asteroseismology \citep{2010aste.book.....A}, which has evolved significantly over the past three decades. Asteroseismology has become a powerful tool for studying various classes of pulsating stars that populate the Hertzsprung-Russell diagram \citep{2021RvMP...93a5001A,2022ARA&A..60...31K}. The field has experienced significant advancements, driven largely by space missions like Convection, Rotation and planetary Transits (\emph{CoRoT}), \emph{Kepler/K2}, and Transiting Exoplanet Survey Satellite (\emph{TESS}) \citep{2009IAUS..253...71B, 2010Sci...327..977B, 2014PASP..126..398H, 2015JATIS...1a4003R}. Although these missions were designed primarily to detect exoplanets, they have yielded a valuable byproduct: the discovery and monitoring of thousands of variable stars \citep{2021RvMP...93a5001A}.

A successful application of asteroseismology is the study of pulsating white dwarf (WD) stars. WD stars are the final remnants of the evolution of all stars with an initial mass below $\sim 8.5-11 M_{\sun}$ (depending on the initial metallicity and input physics, especially on the treatment of convection and its boundaries, see e.g. \cite{2017PASA...34...56D}), and they are thus the endpoint of about 97\% of the stars in the Milky Way, including our Sun \citep{2015ApJ...810...34W}. WDs typically have masses around $0.6 M_{\odot}$ and are expected to have carbon (C) and oxygen (O) cores \citep{2010A&ARv..18..471A}. Most pulsating WDs are classified into DAV (or ZZ Ceti) stars, which have H-rich atmospheres, DBV (or V77 Her) stars which have He-rich atmospheres, and GW Vir stars which have C-, O-, and He-rich atmospheres \citep{2019A&ARv..27....7C}. There are also the pulsating low-mass (LM) and extremely low-mass (ELM) WDs, 
with masses less than $\sim 0.45 M_{\odot}$ and $\sim 0.18-0.20 M_{\odot}$, respectively, and cores likely 
composed of helium \citep{2013A&A...557A..19A, 2016A&A...595A..35I}. In WD asteroseismology, the 
pulsation periods of variable WDs, typically ranging from $100$ s to $6000$ s, are compared to 
theoretical periods calculated for WD models that account for variations in global parameters 
such as stellar mass, effective temperature, He and H layer thickness, core chemical composition, and more \citep{2008ARA&A..46..157W,2008PASP..120.1043F,2010A&ARv..18..471A,2019A&ARv..27....7C}.

A particularly fascinating case is that of pulsating ultra-massive WDs, which have masses 
exceeding $\sim 1.05 M_{\odot}$, atmospheres rich in H (spectral type DA)\footnote{So far, no pulsating ultra-massive WD with He-rich atmosphere (DB spectral class) or C-, O-, and He-rich atmosphere (PG~1159 spectral class) has been discovered.}, and cores likely composed of O and neon (Ne) \citep[see e.g. ][]{2010A&A...512A..10S}. ONe-core ultra-massive WDs
are thought to be formed from single progenitor stars of initial masses in the range $\sim 6.85-
9.20 M_{\odot}$  that experience off-center C burning during the super asymptotic giant branch (SAGB)
\citep{2017PASA...34...56D,2024ApJ...975..259D,2024ApJS..270...29L}. An alternative scenario for the formation 
of ONe-core ultra-massive WDs involves the double WD merger \citep{2021ApJ...906...53S}, although some studies suggest that such mergers could also produce WDs with CO cores \citep[e.g.][]{2022MNRAS.512.2972W}. Nevertheless, the possibility that ultra-massive WDs may harbour CO cores, as is typical of lower-mass WDs, cannot be ruled out \citep{2021A&A...646A..30A}.  To explore this possibility, these authors investigated single-star evolutionary scenarios for the formation of ultra-massive WDs with CO cores, considering the effects of rotation of the degenerate core following core He burning and reduced mass-loss rates in massive AGB stars. 
The existence of ultra-massive CO WDs is supported by the accumulation of UMWDs on the Q-branch of the {\it Gaia} color-magnitude diagram \citep{2019Natur.565..202T,2019ApJ...886..100C,2020ApJ...902...93B,2024Natur.627..286B}, since ONe-core WD models alone cannot reproduce this feature \citep{2021ApJ...911L...5B, 2021A&A...649L...7C, 2024Natur.627..286B}.
Recent mass–radius measurements have also provided independent observational constraints on the core composition of individual ultra-massive WDs, favouring an ONe core in at least one case \citep{2026ApJ..1006..217A}. 
Furthermore, ultra-massive WDs could potentially harbour hybrid cores, comprising CO-Ne 
\citep{2024ApJ...975..259D}. The interest in ultra-massive WDs lies in their potential 
as precursors to Type Ia supernovae \citep{2014ARA&A..52..107M}, the occurrence
of physical processes in the AGB phase \citep{2017PASA...34...56D}, the existence of high-field magnetic WDs \citep{2015SSRv..191..111F}, and the occurrence of double WD mergers \citep{2020A&A...636A..31T}, as well as  their ability to provide insights into the behaviour of matter 
under extreme pressures  and densities, such as crystallization \citep{2022PhR...988....1S}, and the effects of General 
Relativity \citep{2022A&A...668A..58A, 2023MNRAS.523.4492A,2023MNRAS.524.5929C}. 

To date, a limited number of pulsating ultra-massive ZZ Ceti stars have been discovered, although the situation is rapidly improving. Some of the pulsating ultra-massive WDs with masses exceeding $\sim 1 M_{\odot}$ are: BPM~37093 \citep[$M_{\star}= 1.13 M_{\odot}$;][]{1992ApJ...390L..89K}; GD~518 \citep[$M_{\star}= 1.24 M_{\odot}$;][]{2013ApJ...771L...2H}; SDSS~J084021.23+522217.4 \citep[$M_{\star}= 1.16 M_{\odot}$;][]{2017MNRAS.468..239C}; WD~J212402.03$-$600100.0 \citep[$M_{\star}= 1.16 M_{\odot}$;][]{2019MNRAS.486.4574R}; J0204+8713 \citep[$M_{\star}= 1.05 M_{\odot}$;][]{2020AJ....160..252V}; J0551+4135 \citep[$M_{\star}= 1.13 M_{\odot}$;][]{2020AJ....160..252V}; WD~J004917.14$-$252556.81 \citep[$M_{\star} \sim 1.30 M_{\odot}$;][]{2023MNRAS.522.2181K}; and
WD~J0135+5722 \citep[$M_{\star}= 1.15 M_{\odot}$;][]{2025ApJ...980L...9D}.
Their intrinsic faintness makes systematic searches with space-based missions challenging, motivating continued high-speed photometric campaigns with 4-10 m-class telescopes equipped with modern fast imagers such as HiPERCAM and ULTRACAM.

Despite the increasing number of discoveries, asteroseismological analyses of ultra-massive ZZ Cetis remain scarce. Notable exceptions include the studies by \cite{2004ApJ...605L.133M} and \cite{2005ApJ...622..572B} on BPM~37093, \cite{2019A&A...632A.119C} on BPM~37093, GD~518, and SDSS~J0840+5222, and \cite{2023MNRAS.522.2181K} and \cite{2025ApJ...988...32C} on WD~J004917.14-252556.81. 

It is a well-known fact that, to accurately determine the internal structure and composition of WDs, asteroseismology requires the use of stellar models with chemical structures that closely match predictions from stellar evolutionary theory. Indeed, the percentage of crystallized mass and chemical structure are crucial for determining pulsation periods that can be compared with observed periods.
We note that only a few studies have employed fully evolutionary WD models, including \cite{2019A&A...632A.119C}, \cite{2023MNRAS.522.2181K}, and \cite{2025ApJ...988...32C}.
These authors employed evolutionary models of ultra-massive ZZ Ceti stars with ONe cores that significantly expand upon the foundational model set presented by \cite{2019A&A...625A..87C}, particularly in terms of stellar mass values and H envelope thicknesses. This expanded set of models has not been thoroughly described previously. This paper addresses this gap by providing a detailed presentation of these models and their pulsational properties. Additionally, we introduce a new set of models for ultra-massive ZZ Ceti stars with CO cores, whose existence has been suggested by \citep{2021A&A...646A..30A}. We present their pulsational characteristics and discuss their implications for asteroseismology. Both sets of models (ONe-- and CO-cores) have been specifically designed to facilitate detailed asteroseismological analyses of pulsating ultra-massive WDs.

The paper is organized as follows: in Section \ref{code}, we present a summary of the numerical codes, and the treatment of
crystallization and Coulombian diffusion of ions together with the basics of the pulsation code. In
Sect. \ref{sect:models} we briefly describe the grid of evolutionary models
for the different core chemical compositions.  In Sect. \ref{sect:structure} we discuss the structural properties of our models and analyse the impact of crystallization for both sets of models. Section \ref{sect:pulsation} is devoted to studying the differences in the pulsation properties of models with different core compositions,  assessing the impact of the different crystallization degrees on the
pulsation spectrum of our CO- and ONe-core WD models. Finally, in Sect. \ref{sect:conclusions} we summarize the main findings of this work.

\section{Evolutionary code and input physics}
\label{code}
In this section, we describe the evolutionary and pulsation codes and the main physical ingredients adopted in our calculations. We first describe the LPCODE evolutionary modelling, followed by the treatment of crystallization and phase separation. We then briefly describe the pulsation calculations.

\subsection{LPCODE}
The WD evolutionary models presented in this work have been computed using
the {\tt LPCODE}  stellar evolutionary code that has  been widely used
to  study  the evolution  of  low-mass  and WD  stars  \citep[see][for
  details  about  the code]  {2003A&A...404..593A,2005A&A...435..631A,
  2015A&A...576A...9A,  2016A&A...588A..25M}.  {\tt  LPCODE} has  been
tested  and  calibrated  with  other  stellar  evolutionary  codes  in
different   evolutionary  stages,   such  as   the  red   giant  phase
\citep{2020A&A...635A.164S,  2020A&A...635A.165C}  and  the  WD  stage
\citep{2013A&A...555A..96S, 2017ApJ...839...11C,2022MNRAS.511.5198C,2022A&A...663A.167A,
  2024ApJ...964...30C}.  The radiative and conductive opacities are taken from OPAL \citep{1996ApJ...464..943I} and from \cite{2007ApJ...661.1094C}, respectively. In the low-temperature regime, the code accounts for molecular radiative opacities with varying C-to-O ratios, computed by \cite{2005ApJ...623..585F}.  The equation of state for the low-density regime is taken from \cite{1979A&A....72..134M}. In contrast, for the high-density regime, we employ the equation of state of \cite{1994ApJ...434..641S}, which includes all the important contributions for both the solid and liquid phases. The code treats convection within the standard mixing length formulation, as given by the ML2 parametrization \citep{1990ApJS...72..335T}.
We considered the neutrino emission rates of \cite{1996ApJS..102..411I}
for pair, photo, and bremsstrahlung processes, whereas for plasma
processes we follow the prescription from \cite{1994ApJ...425..222H}.

{\tt  LPCODE}   considers  a  
full-implicit  treatment  of  time-dependent  element  diffusion  that
includes  thermal and  chemical diffusion  and gravitational  settling
\citep{2020A&A...633A..20A},  outer  boundary conditions  provided  by
nongray            model            atmospheres            \citep[for
  references]{2012A&A...546A.119R,2017ApJ...839...11C,2018MNRAS.473..457R},
and  a full  treatment of  energy  sources, in particular, the  energy
contribution ensuing  from the phase separation of core  chemical species
upon crystallization.   
The treatment  of crystallization is  based on
the phase diagrams of  \cite{2010PhRvL.104w1101H} for
dense  CO mixtures,  and  that of  \cite{2010PhRvE..81c6107M} for  ONe
mixtures. In  our treatment  of  element
diffusion, we  include  the effect of Coulomb  separation of
ions \citep{2010ApJ...723..719C,2013PhRvL.111p1101B},  as a  result of
which  ions with  larger atomic numbers $Z$  should  move to  deeper layers
\citep[][]{2020A&A...644A..55A}.

For the unstable layers in the core, the chemical elements are mixed at the beginning of the cooling path of the WD. This mixing is the result of the inversion of the mean molecular weight in the core, and is performed by assuming it to be instantaneous. Additional processes that change the chemical abundances during the WD evolution are due to the action of element
diffusion,  gravitational settling, and chemical and thermal
diffusion.

\subsection{Crystallization and phase separation}
\label{sect:cryst}

As WDs cool down, the high densities in their cores lead to the transition of the dense, strongly coupled Coulomb plasma into a solid crystalline lattice \citep{1968ApJ...151..227V}. This phase transition is governed by the ion-coupling parameter, $\Gamma$, defined as the ratio of the Coulomb potential energy between neighboring ions to their average thermal energy:

\begin{equation}
    \Gamma \equiv \langle Z^{5/3} \rangle e^2/a_{\rm e} k_{\rm B} T
\end{equation}
\noindent
Here $a_{\rm e}$ is the interelectronic distance, $\langle Z^{5/3} \rangle$ is an average (by number) over the ion charges, and $k_{\rm B}$ Boltzmann's constant.  The other symbols have their usual meaning. 
  The crystallization process starts when the Coulomb interaction energy between nearby ions is larger than their corresponding thermal energy, i.e., $\Gamma$ is larger than a certain value, which depends on the adopted phase diagram, \citep[see][for more details]{2019A&A...625A..87C}. 
This process leads to two additional energy sources:
the release of latent heat and the release of gravitational energy
associated with changes in the chemical composition profile \citep{1988A&A...193..141G,1988Natur.333..642G,2009ApJ...693L...6W}. 

In this work, we included these two additional energy sources self-consistently and coupled to the equations of stellar evolution. The contribution
of the energy released from the chemical redistribution and latent heat was included in the luminosity equation.
The redistribution of the chemical elements following the phase separation and their associated release of energy has been applied according to the procedure described in \cite{2010ApJ...719..612A}  \citep[see also][]{2019A&A...625A..87C,2022MNRAS.511.5198C}.

\begin{figure}
  \includegraphics[width=\columnwidth]{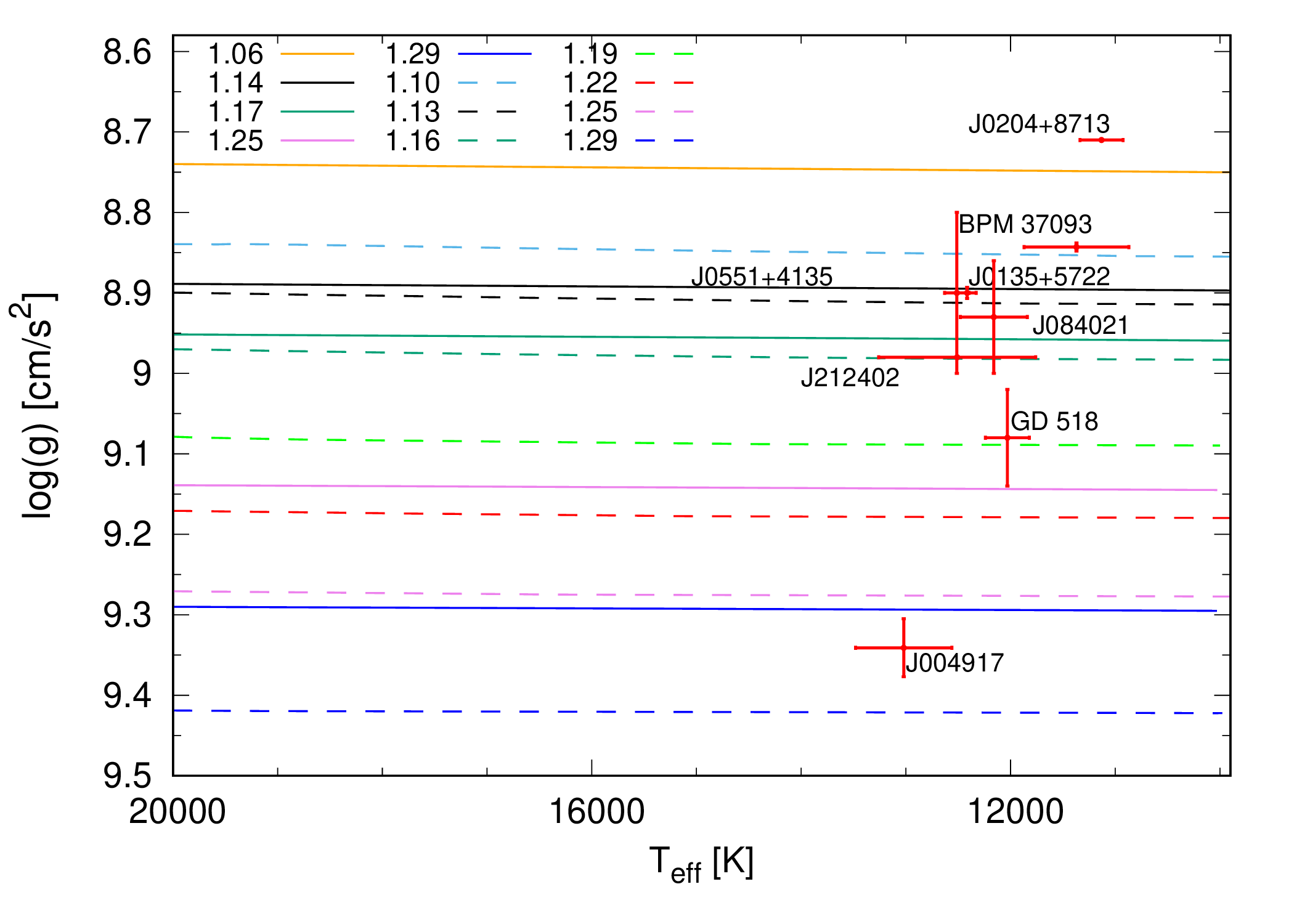}
  \caption{$\rm Log(g)-T_{eff}$ diagram for our CO- and ONe-core evolutionary sequences with canonical (thick) envelopes (solid and dashed lines, respectively). We also include the spectroscopic determinations for some of the already known pulsating ultra-massive DA (see text).}
\label{fig:HR}
\end{figure}

\begin{table}[ht!]
\caption{ Hydrogen and Helium content for all our ONe-core WD evolutionary sequences.}
\resizebox{\columnwidth}{!}{\begin{tabular}{lllll}
\hline
\hline
$M_{\rm WD}/M_{\odot}$& $M_{H}/M_{\star}$ & -log$(M_{\rm H}/M_{\star})$ & $M_{\rm He}/M_{\star}$ & -log$(M_{\rm He}/M_{\star})$ \\
\hline

1.098 & 1.46$\times 10^{-06}$ & 5.83  & 0.00029 & 3.52 \\
   & 2.02$\times 10^{-07}$ & 6.69  & 0.00029& 3.52\\
  & 1.00$\times 10^{-07}$ & 6.99  & 0.00029 & 3.52 \\
  & 2.03$\times 10^{-08}$ & 7.69  & 0.00029& 3.52\\
   & 1.00$\times 10^{-08}$ & 7.99 & 0.00029 & 3.52 \\
   & 1.00$\times 10^{-09}$ & 8.99  & 0.00029 & 3.52\\
   & 2.04$\times 10^{-10}$ & 9.68  & 0.00029 & 3.52\\
  & 6.46$\times 10^{-11}$ & 10.18  & 0.00029 & 3.52\\
\\
 1.128  & 1.50$\times 10^{-06}$ & 5.82  & 0.00022 & 3.64\\
   & 2.02$\times 10^{-07}$ & 6.69  & 0.00022 & 3.64\\
  & 1.00$\times 10^{-07}$ & 6.99  & 0.00022 & 3.64\\
   & 2.03$\times 10^{-08}$ & 7.69  & 0.00022 & 3.64\\
  & 6.43$\times 10^{-09}$ & 8.19  & 0.00022 & 3.64\\
   & 2.03$\times 10^{-09}$ & 8.69  & 0.00022 & 3.64\\
  & 6.45$\times 10^{-10}$ & 9.19 & 0.00022 & 3.64\\
   & 6.43$\times 10^{-11}$ & 10.19  & 0.00022 & 3.64\\
\\
 1.159 & 1.00$\times 10^{-07}$ & 6.99  & 0.00015 & 3.80\\
 & 8.05$\times 10^{-08}$ &7.09  & 0.00015 & 3.80\\
     & 2.03$\times 10^{-08}$ & 7.69  & 0.00015 & 3.80\\
   & 1.00$\times 10^{-08}$ & 7.99  & 0.00015 & 3.80\\
   & 2.03$\times 10^{-09}$ & 8.69  & 0.00015 & 3.80\\
 & 1.00$\times 10^{-09}$ & 8.99  & 0.00015 & 3.80\\
   & 6.49$\times 10^{-11}$ & 10.18  & 0.00015 & 3.80\\
\\
 1.192  & 1.52$\times 10^{-06}$ & 5.81  & 0.00011 & 3.95\\
  & 2.02$\times 10^{-07}$ & 6.69  & 0.00011 & 3.95\\
   & 6.41$\times 10^{-08}$ & 7.19  & 0.00011 & 3.95\\
   & 2.02$\times 10^{-08}$ & 7.69  & 0.00011 & 3.95\\
   & 6.42$\times 10^{-09}$ & 8.19  & 0.00011 & 3.95\\
   & 2.03$\times 10^{-09}$ & 8.69  & 0.00011 & 3.95\\
   & 5.98$\times 10^{-10}$ & 9.22  & 0.00011 & 3.95\\
   & 2.03$\times 10^{-10}$ & 9.69  & 0.00011 & 3.95\\
   & 6.45$\times 10^{-11}$ & 10.18  & 0.00011 & 3.95\\
\\
 1.225  & 1.52$\times 10^{-06}$ & 5.81  & 6.37$\times 10^{-05}$ & 4.19\\
   & 2.02$\times 10^{-07}$ & 6.69  & 6.50$\times 10^{-05}$ & 4.18\\
   & 6.39$\times 10^{-08}$ & 7.19  & 6.51$\times 10^{-05}$ & 4.18\\
   & 2.02$\times 10^{-08}$ & 7.69  & 6.52$\times 10^{-05}$ & 4.18\\
   & 6.44$\times 10^{-09}$ & 8.19  & 6.52$\times 10^{-05}$ & 4.18\\
   & 2.02$\times 10^{-09}$ & 8.69  & 6.52$\times 10^{-05}$ & 4.18\\
   & 6.43$\times 10^{-10}$ & 9.19  & 6.52$\times 10^{-05}$ & 4.18\\
  & 2.03$\times 10^{-10}$ & 9.69  & 6.52$\times 10^{-05}$ & 4.18\\
   & 6.43$\times 10^{-11}$ & 10.19  & 6.52$\times 10^{-05}$ & 4.18\\
\\
 1.255  & 1.47$\times 10^{-06}$ & 5.83  & 4.01$\times 10^{-05}$ & 4.39\\
 & 2.02$\times 10^{-07}$ & 6.69  & 4.14$\times 10^{-05}$ & 4.38\\
   & 6.41$\times 10^{-08}$ & 7.19  & 4.15$\times 10^{-05}$ & 4.38\\
   & 2.02$\times 10^{-08}$ & 7.69  & 4.16$\times 10^{-05}$ & 4.38\\
   & 6.42$\times 10^{-09}$ & 8.19  & 4.16$\times 10^{-05}$ & 4.38\\
   & 2.02$\times 10^{-09}$ & 8.69  & 4.16$\times 10^{-05}$ & 4.38\\
   & 6.43$\times 10^{-10}$ & 9.19  & 4.16$\times 10^{-05}$ & 4.38\\
   & 2.03$\times 10^{-10}$ & 9.69  & 4.16$\times 10^{-05}$ & 4.38\\
   & 6.44$\times 10^{-11}$ & 10.19  & 4.16$\times 10^{-05}$ & 4.38\\
\\
 1.291  & 1.42$\times 10^{-06}$ & 5.84 & 1.66$\times 10^{-05}$ & 4.77\\
   & 8.46$\times 10^{-08}$ & 7.07  & 1.79$\times 10^{-05}$ & 4.74\\
   & 5.78$\times 10^{-08}$ & 7.23  & 1.79$\times 10^{-05}$ & 4.74\\
   & 2.03$\times 10^{-08}$ & 7.69  & 1.80$\times 10^{-05 }$ & 4.74\\
   & 6.43$\times 10^{-09}$ & 8.19  & 1.80$\times 10^{-05}$ & 4.74\\
   & 2.03$\times 10^{-09}$ & 8.69  & 1.80$\times 10^{-05}$ & 4.74\\
   & 6.43$\times 10^{-11}$ & 10.19  & 1.80$\times 10^{-05}$ & 4.74\\

\hline
\end{tabular}
}
\label{tab:one-models}
\end{table}

 Other processes can also contribute to the cooling delay of WDs. In particular, \(^{22}\mathrm{Ne}\) distillation has been proposed as a possible mechanism for producing significant cooling delays in WDs with enhanced \(^{22}\mathrm{Ne}\) abundances (Blouin et al. 2021). Given the low \(^{22}\mathrm{Ne}\) abundance in our models, we do not expect this process to significantly modify the cooling properties of our ultra-massive ZZ Ceti models, and therefore we do not include it in our calculations.

\subsection{Coulombian diffusion of ions}
\label{coulomb}

\cite{2020A&A...644A..55A} have shown that the Coulomb diffusion of ions profoundly affects the diffusion flux in massive WDs, driving the gravitational settling of ions in a two-component plasma with the same mass-to-charge number ratio ($A/Z$). Particularly, this effect is more remarkable in ultra-massive white dwarfs ($M_{*}\ge1M_{\odot}$) and in WDs with low He content, and alters the internal chemical profiles throughout the evolution of the WD. As a result, this process prevents the strong inward diffusion of helium toward the core, leading to the formation of a pure-helium buffer bounded by two separate chemical interfaces—a structure that does not form when Coulomb diffusion is neglected.

While the impact of Coulomb diffusion on the cooling properties of WD is barely negligible, these changes in the internal chemical distribution have a measurable impact on the pulsational properties of WDs. For the range of masses of our interest of ZZ Ceti stars, the inclusion of Coulomb separation leads to substantial changes in the predicted g-mode pulsation periods, with deviations up to 15\% \citep{2020A&A...644A..55A}. 
This means that Coulomb diffusion is a critical physical process and must be taken into account when computing ultra-massive WD models for detailed asteroseismological analyses of massive ZZ Ceti stars.

\subsection{Pulsation code}
\label{LP-PUL}

The non-radial $g$-mode pulsations of our DA WD models were computed using the adiabatic version of the {\tt LP-PUL} pulsation code \citep{2006A&A...454..863C}. 
The effects of crystallization on the pulsation properties were taken into account by adopting the "hard sphere" boundary conditions, which assume that the amplitude of the eigenfunctions of $g$-modes is negligible below the solid/liquid interface due to the non-shear modulus of the solid, as
compared with the amplitude in the fluid region
\citep[see][]{1999ApJ...526..976M}. In our code, the inner boundary
condition is not the stellar center but instead the mesh-point
corresponding to the crystallization front moving toward the surface
\citep[see][]{2004A&A...427..923C,2005A&A...429..277C,2013ApJ...779...58R, 2019A&A...621A.100D, 2019A&A...632A.119C}. 

For  $g$-modes  with  high   radial  order
$k$  (long  periods),  the separation  of consecutive  periods ($|\Delta  k|= 1$)  becomes nearly constant  at a  value  given  by the  asymptotic  theory of  non-radial stellar pulsations.   Specifically,  the  asymptotic  period  spacing  is given by \citep{1990ApJS...72..335T}:

\begin{equation} 
\Delta \Pi_{\ell}^{\rm a}= \Pi_0 / \sqrt{\ell(\ell+1)},  
\label{aps}
\end{equation}

\noindent where  $\ell$ is the spherical-harmonic (angular) degree and

\begin{equation}
\Pi_0= 2 \pi^2 \left[\int_{r_1}^{r_2} \frac{N}{r} dr\right]^{-1}.
\label{p0}
\end{equation}

\noindent The squared Brunt-V\"ais\"al\"a frequency ($N$) is computed as

\begin{equation}
N^2= \frac{g^2 \rho}{P}\frac{\chi_{\rm T}}{\chi_{\rho}}
\left[\nabla_{\rm ad}- \nabla + B\right],
\label{bv}
\end{equation}

\noindent where $\nabla$ and $\nabla_{\rm ad}$ are the actual and adiabatic temperature gradients, respectively and the compressibilities are defined as
\citep{1990ApJS...72..335T,1991ApJ...367..601B}:

\begin{equation}
\chi_{\rho}= \left(\frac{\partial ln P}{\partial ln \rho}\right)_{{\rm T}, \{\rm X_i\}}\ \ \
\chi_{\rm T}= \left(\frac{\partial ln P}{\partial ln T}\right)_{\rho, \{\rm X_i\}}.
\end{equation}

\noindent The Ledoux term $B$ is computed as 

\begin{equation}
B= -\frac{1}{\chi_{\rm T}} \sum_1^{M-1} \chi_{\rm X_i} \frac{\partial ln
  X_i}{\partial ln P},
\label{BLedoux}
\end{equation}

\noindent where  $X_i$ is the mass fraction of chemical species \(i\), and \(M\) is the total number of chemical species and 
\begin{equation}
\chi_{\rm X_i}= \left(\frac{\partial ln P}{\partial ln X_i}\right)_{\rho, {\rm T},
  \{\rm X_{j \neq i}\}}.
\end{equation}

The computation of the Ledoux term $B$ has been generalized to
include the effects  of having  multiple chemical species ($^{1}$H, $^{4}$He, $^{12}$C, $^{16}$O, $^{20}$Ne, $^{23}$Na, $^{24}$Mg) varying  in  abundance. 

\section{ONe- and CO-core ultramassive WD models}
\label{sect:models}

In this Section, we present the most important structural characteristics of our single-evolution numerical models. While the He content across all our WD sequences is dictated by the
progenitor's evolutionary history, the maximum H content is chosen to prevent
the occurrence of H thermonuclear flashes during the cooling phase.

\begin{table}[ht!]
\caption{Hydrogen and Helium content for all our CO-core WD evolutionary sequences. }
\resizebox{\columnwidth}{!}{\begin{tabular}{lllll}

\hline
\hline
$M_{\rm WD}/M_{\odot}$& $M_{H}/M_{\star}$ & -log$(M_{\rm H}/M_{\star})$ & $M_{\rm He}/M_{\star}$ & -log$(M_{\rm He}/M_{\star})$ \\
\hline
1.059 & 1.98$\times 10^{-06}$ & 5.70 & 0.0051 & 2.28  \\
 & 1.96$\times10^{-07}$ & 6.70 & 0.0051 & 2.28 \\
& 6.30$\times10^{-08}$ & 7.20 & 0.0051 & 2.28  \\
 & 1.99$\times10^{-08}$ & 7.69 & 0.0051 & 2.28  \\
 & 3.91$\times10^{-09}$ & 8.40 & 0.0051 & 2.28  \\
 & 1.85$\times10^{-09}$ & 8.73 & 0.0051 & 2.28  \\
 & 6.32$\times10^{-10}$ & 9.19 & 0.0051 & 2.28  \\
 & 2.00$\times10^{-10}$ & 9.69 & 0.0051 & 2.28 \\
 & 6.36$\times10^{-11}$ & 10.19 & 0.0051 & 2.28 \\
\\
1.138 & 1.71$\times10^{-06}$ & 5.76 & 0.0029 & 2.52 \\
 & 1.99$\times10^{-07}$ & 6.70 & 0.0029 & 2.52 \\
 & 6.30$\times10^{-08}$ & 7.20 & 0.0029 & 2.52 \\
 & 1.99$\times10^{-08}$ & 7.69 & 0.0029 & 2.52 \\
 & 6.29$\times10^{-09}$ & 8.20 & 0.0029 & 2.52 \\
 & 2.00$\times10^{-09}$ & 8.69 & 0.0029 & 2.52 \\
 & 5.31$\times10^{-10}$ & 9.27 & 0.0029 & 2.52 \\
 & 1.57$\times10^{-10}$ & 9.80 & 0.0029 & 2.52 \\
 & 6.32$\times10^{-11}$ & 10.19 & 0.0029 & 2.52 \\
\\
1.168 & 1.80$\times10^{-06}$ & 5.74 & 0.0024 & 2.61 \\
 & 1.99$\times10^{-07}$ & 6.70 & 0.0024 & 2.61 \\
 & 6.30$\times10^{-08}$ & 7.20 & 0.0024 & 2.61 \\
 & 1.99$\times10^{-08}$ & 7.69 & 0.0024 & 2.61 \\
 & 6.30$\times10^{-09}$ & 8.20 & 0.0024 & 2.61 \\
 & 2.00$\times10^{-09}$ & 8.69 & 0.0024 & 2.61 \\
 & 6.32$\times10^{-10}$ & 9.19 & 0.0024 & 2.61 \\
 & 1.08$\times10^{-10}$ & 9.96 & 0.0024 & 2.61 \\
 & 6.29$\times10^{-11}$ & 10.20 & 0.0024 & 2.61 \\
\\
1.243 & 1.62$\times10^{-06}$ & 5.78 & 0.0019 & 2.72 \\
 & 1.99$\times10^{-07}$ & 6.70 & 0.0019 & 2.72 \\
 & 6.31$\times10^{-08}$ & 7.19 & 0.0019 & 2.72 \\
 & 1.99$\times10^{-08}$ & 7.69 & 0.0019 & 2.72\\
 & 6.30$\times10^{-09}$ & 8.20 & 0.0019 & 2.72 \\
 & 1.99$\times10^{-09}$ & 8.69 & 0.0019 & 2.72 \\
 & 6.32$\times10^{-10}$ & 9.19 & 0.0019 & 2.72 \\
 & 2.00$\times10^{-10}$ & 9.69 & 0.0019 & 2.72 \\
 & 6.30$\times10^{-11}$ & 10.20 & 0.0019 & 2.72 \\
\\

1.291 & 1.61$\times10^{-06}$ & 5.79 & 0.0013 & 2.85 \\
 & 1.99$\times10^{-07}$ & 6.69 & 0.0013 & 2.85 \\
 & 6.32$\times10^{-08}$ & 7.19 & 0.0013 & 2.85 \\
 & 2.00$\times10^{-08}$ & 7.69 & 0.0013 & 2.85 \\
 & 6.31$\times10^{-09}$ & 8.19 & 0.0013 & 2.85 \\
 & 2.00$\times10^{-09}$ & 8.69 & 0.0013 & 2.85 \\
 & 6.35$\times10^{-10}$ & 9.19 & 0.0013 & 2.85 \\
 & 2.00$\times10^{-10}$ & 9.69 & 0.0013 & 2.85 \\
 & 6.32$\times10^{-11}$ & 10.19 & 0.0013 & 2.85 \\
\hline
\end{tabular}
}
\label{tab:co-models}
\end{table}
\subsection{ONe-core models}
\label{ONe}

The evolution of ONe core WD progenitors ($7 \simeq M_\odot \lesssim M_{\text{ZAMS}} \lesssim 10~M_\odot)$ prior to carbon ignition closely resembles that of CO core WD progenitors \citep{1994ApJ...434..306G, 2006A&A...448..717S, 2010A&A...512A..10S}. This evolutionary path can be summarized as follows. During the main sequence, hydrogen is burned via the CNO cycle in a convective core. Once central hydrogen is exhausted, the core contracts and heats up, causing hydrogen burning to shift to a shell and initiating the red giant branch phase. During this stage, the stellar envelope expands and cools, developing a deep convective zone that transports the products of hydrogen burning to the surface in an episode known as the first dredge-up. Once the central temperature exceeds ($2\times10^8,\mathrm{K}$), helium ignites stably in the core, releasing large amounts of energy and giving rise to a convective core. Following central He exhaustion, the star develops a degenerate CO core, helium burning shifts to a shell, and the star enters a second giant-branch phase. This phase, known as the super asymptotic giant branch (SAGB), is also characterized by the development of a deep convective envelope capable of dredging up nuclearly processed material to the stellar surface in an episode known as the second dredge-up.

The size of the He-exhausted core, which is critical for the subsequent evolution of the star, depends primarily on two factors. The first is the size of the central He-burning convective core, which in turn depends on the treatment of convective boundaries and, in particular, on the inclusion or omission of extra mixing \citep[e.g.,][]{1985ApJ...294L..31C, 2012A&A...537A.146E,2016MNRAS.456.3866C, 2020MNRAS.493.4748W}. The second is the depth of the second dredge-up episode, which also depends on the treatment of convective boundaries.

If the mass of the degenerate CO core exceeds ($1.05~M_\odot$), carbon burning ignites off-centre as a result of the high efficiency of central neutrino cooling. This ignition proceeds as a thermal runaway, or C-flash, releasing sufficient energy to generate an inner convective zone. Depending on the star's initial mass, a different number of additional flashes may occur before the carbon-burning flame reaches the centre of the star. As a result of carbon burning, these stars develop cores composed primarily of $^{16}\mathrm{O}$ and $^{20}\mathrm{Ne}$, with traces of $^{23}\mathrm{Na}$ and $^{24}\mathrm{Mg}$.
 \footnote{Note that stars above the upper mass threshold of ($\simeq 10~M_\odot$) undergo supernova explosions.  SAGB stars with initial masses near the lower threshold for carbon ignition (($\simeq 7~M_\odot$)) are unable to propagate the carbon-burning flame into the central regions and therefore end their evolution as hybrid CONe white dwarfs  \citep[e.g.][]{2013ApJ...772...37D, 2015MNRAS.446.2599D,2017PASA...34...56D}. These last objects evolve substantially differently from those composed of pure CO cores and, consequently, reflect different pulsation properties, mostly driven by differences in their
crystallized cores. As these hybrid-core WDs are restricted to a small range of initial masses, $M_{\rm ini} \lesssim M_{\star}/M_{\odot} \lesssim M_{\rm ini}+0.25$ \citep{2024ApJ...975..259D}, where $M_{\rm ini}$ is the minimal stellar mass for a ZAMS progenitor to ignite C, we do not consider these structures in this work.}

The initial ONe-core WD models adopted here are the same as presented in \cite{2019A&A...625A..87C, 2019A&A...621A.100D,2019A&A...632A.119C} updated with the extra physical ingredient of the Coulombian diffusion of ions \citep{2020A&A...644A..55A} as pointed in Section \ref{coulomb}.
Another update with respect to the previous grid of models is that now we have computed a finer grid, with stellar masses $M_{\star}/M_{\odot}=$ 1.10, 1.13, 1.16, 1.19, 1.22, 1.25 and 1.29, and total hydrogen masses of
$\rm -11\lesssim log(M_{\rm H}/M_{\rm WD})\lesssim -6$ with a step of 0.5 (see Table \ref{tab:one-models}), which is better suited for asteroseismic studies. In particular, the initial models with masses 1.13, 1.19, and 1.25 $M_{\odot}$ are obtained by correctly interpolating, at high temperatures,
the chemical profiles of models with the nearest available masses.

It is worth briefly discussing the core chemical composition
of stars that ignite carbon in their interiors in the light of
recent works. 
Recently, \cite{2018MNRAS.480.1547L} found WD models of masses higher than $1.15\,M_{\odot}$  with core compositions and sizes differing substantially from those obtained by previous works. These exotic cores show compositions dominated by $^{20}$Ne (Ne-O-Mg) that are not in agreement with those obtained by different authors in the past \citep[e.g.,][]{1996ApJ...460..489R,2006A&A...448..717S,2013ApJ...772...37D} where the predominant element in the core is $^{16}$O.
However, \cite{2022A&A...659A.150D} demonstrated that these structures were a numerical artifact and were related to the treatment of physical ingredients (incomplete nuclear networks and extreme mass loss and extra mixing process) during the computation of the fully evolutionary sequences.  

On the other hand, \cite{2024ApJ...975..259D} explored the 
uncertainties associated with the physical processes that built up the core structure of UM WDs during the progenitor evolution, such as the $^{12}$C+$^{12}$C fusion reaction rate and its $\alpha$ and $p$ exit channels. The authors found that uncertainties in the branching ratios of the exit channels cause the largest discrepancies in the chemical composition of UMWD cores. However, these uncertainties have quite a small impact on the pulsation properties at the ZZ Ceti stage.
Another result derived is that for a specific range of masses, carbon burns partially in the models, leaving a final chemical structure at the end of the C-burning phase that consists of a CO-core surrounded by an ONe mantle. Depending on the amount of $^{20}$Ne produced during this stage, the progeny could be a CO-core WD or a hybrid CONe-core WD.

\subsection{CO-core models}
\label{CO}
 In this section we present CO-core UMWD models from a scenario in which the progenitor star rotates, and C-ignition is avoided.

 The initial CO-core UMWD models presented here are the result of the complete evolution of the progenitor stars from the zero-age main sequence until advanced
stages of the thermally pulsing AGB computed in \cite{2021A&A...646A..30A}, with the Monash-Mount Stromlo code {\tt MONSTAR} \citep{1987PASA....7...75W, 1996ApJ...473..383F, 2008A&A...490..769C, 2013A&A...557A.106G,2018PASA...35...38G}.
 \textsc{monstar} was modified to include the simplified model of rotation in \cite{1996ApJ...472..783D}.
 In this work, we consider the chemical profiles that result from the scenario where the rotation parameter is set to $f=\sqrt{\frac{\omega}{\omega_{crit}}}=$0.015  for models with initial masses 5 $\leq M_{ZAMS}/M_{\odot} \leq$ 8. This choice is motivated by the fact that the resulting models contemplate CO-core WDs with masses from 1.05 to 1.29 $M_{\odot}$, thus covering the range of stellar masses of interest.

 CO-core UMWD progenitors resulting from the rotation scenario can have initial masses down to 5$M_{\odot}$. The effect of rotation in the core during post-He-core burning is translated into a slower increase in the He-burning shell temperature, thus to a slower expansion and decrease in the H-burning shell temperature, delaying the development of the second dredge-up, leading to a higher CO core growth. In addition, the lifting effect of rotation reduces the internal pressure and the maximum temperature, preventing the onset of carbon burning. This results in a mass of the CO core larger than that at which carbon burning is expected in the absence of rotation  and a larger unburnt He-content (see next Section). Finally,  the mass of the degenerate CO core, i. e., approximately the core of the future WD, will be larger than 1.05 $M_{\odot}$ before reaching the thermally pulsing asymptotic giant branch  (TP-AGB) \citep{2021A&A...646A..30A}. 
Because internal angular momentum is expected to be conserved during the transition from the AGB to the hot WD stage, we assume no He is burnt during the hot stages of WD evolution.

 An alternative evolutionary path for the formation of CO-core UMWDs is related to the so-called reduced mass loss scenario. 
In contrast to the rotation channel, progenitors of CO-core UMWDs from a reduced mass-loss scenario avoid C-ignition because they do not reach the minimum CO-core mass required for carbon burning before the TP-AGB, and their cores grow slowly during the TP-AGB \citep{2021A&A...646A..30A}. The main difference of the chemical structure of the resulting WDs with respect to the rotation scenario, lies in the mass of the He mantle which, in this case, is significantly smaller. The global properties of these objects have been studied by \cite{2022MNRAS.511.5198C}, where the authors adopt the chemical structure derived for a 7.8 $M_{\odot}$ progenitor ($M_{\rm WD}=1.156M_{\odot}$) and scale the stellar mass to 1.10, 1.16, 1.22 and 1.29$M_{\odot}$. Although the assumption of scaling the stellar masses is correct for studying the main properties of ultra-massive CO-core WDs, it is less suited for asteroseismic studies and will not be considered in this work. 

Specifically, we computed WD evolutionary sequences for $M_{\rm WD}/M_{\odot}=$1.05, 1.14, 1.17, 1.25 and 1.29. The total H content considered is the same as in the ONe--core models, $\rm -11\lesssim log(M_{\rm H}/M_{\rm WD})\lesssim -6$ with a step of 0.5 (see Table \ref{tab:co-models}). 
 
In Fig. \ref{fig:HR}, we present the evolutionary tracks corresponding to the higher H-content sequences in the $\rm log(g)-T_{\rm eff}$ plane (near the DA WD instability strip for clarity) for the ONe- and CO-core WD evolutionary sequences. Additionally, we included the atmospheric parameters ($\rm log(g)$ and $\rm T_{eff}$ and their errors) of some of the pulsating ultra-massive DA WD known to date: BPM~37093, GD~518, SDSS~J084021.23+522217.4, WD~J212402.03$-$600100.0, J0204+8713, J0551+4135, WD~J004917.14$-$252556.81, and WD~J0135+5722.
As depicted, the observed ultra-massive ZZ Ceti stars predominantly cluster in the temperature range of $10,000 \text{ K} \lesssim T_{\text{eff}} \lesssim 13,000 \text{ K}$, with surface gravities spanning $8.7 \lesssim \log(g) \lesssim 9.35$.
Comparing these spectroscopic determinations to our canonical sequences confirms the ultra-massive nature of these targets.
As can be seen, in this parameter space, the CO and ONe-core tracks closely overlap, highlighting the degeneracy between mass and core composition that could be resolved by performing asteroseismic analysis to probe the inner composition of these objects.

\section{Structural properties and crystallization}
\label{sect:structure}
In this section, we describe and compare the evolutionary properties of our ultramassive CO- and ONe-core WD models coming from single- star evolution progenitors,
considering both rotating and non-rotating channels.
For this comparison, we consider models with a stellar mass of $M_{\rm WD} \approx 1.29 M_{\odot}$ 
with a hydrogen content of $\log(M_H/M_*) \approx -6$.

\subsection{Chemical stratification and helium content}

The chemical structures of these two types of ultra-massive WDs differ substantially, reflecting their distinct formation channels. The ONe-core models are characterized by cores composed primarily of $^{16}\text{O}$ and $^{20}\text{Ne}$, with traces of $^{23}\text{Na}$ and $^{24}\text{Mg}$. On the other hand, ultra-massive CO-core models formed via the rotation scenario maintain a CO core because the rotational lifting reduces core pressure and temperature, preventing carbon ignition even in cores more massive than 1.05 $M_{\odot}$. 

A distinctive feature of the UMCO WD formed through rotation is its significantly larger helium content compared to the ONe-core WD, as shown in Tables \ref{tab:one-models} and \ref{tab:co-models}. This feature is a direct consequence of the lower temperature and pressure resulting from core rotation during the progenitor's evolution, which favours not only the formation of a less degenerate core but also a less effective He shell burning. As a consequence, a larger unburnt He content is found above the CO-core and will remain throughout the entire WD lifetime. This feature is not seen in other ultra-massive CO-core WD models \citep[see][]{2021A&A...646A..30A} and is a particular characteristic of the rotation scenario.

\begin{figure}
  \includegraphics[width=0.9\columnwidth]{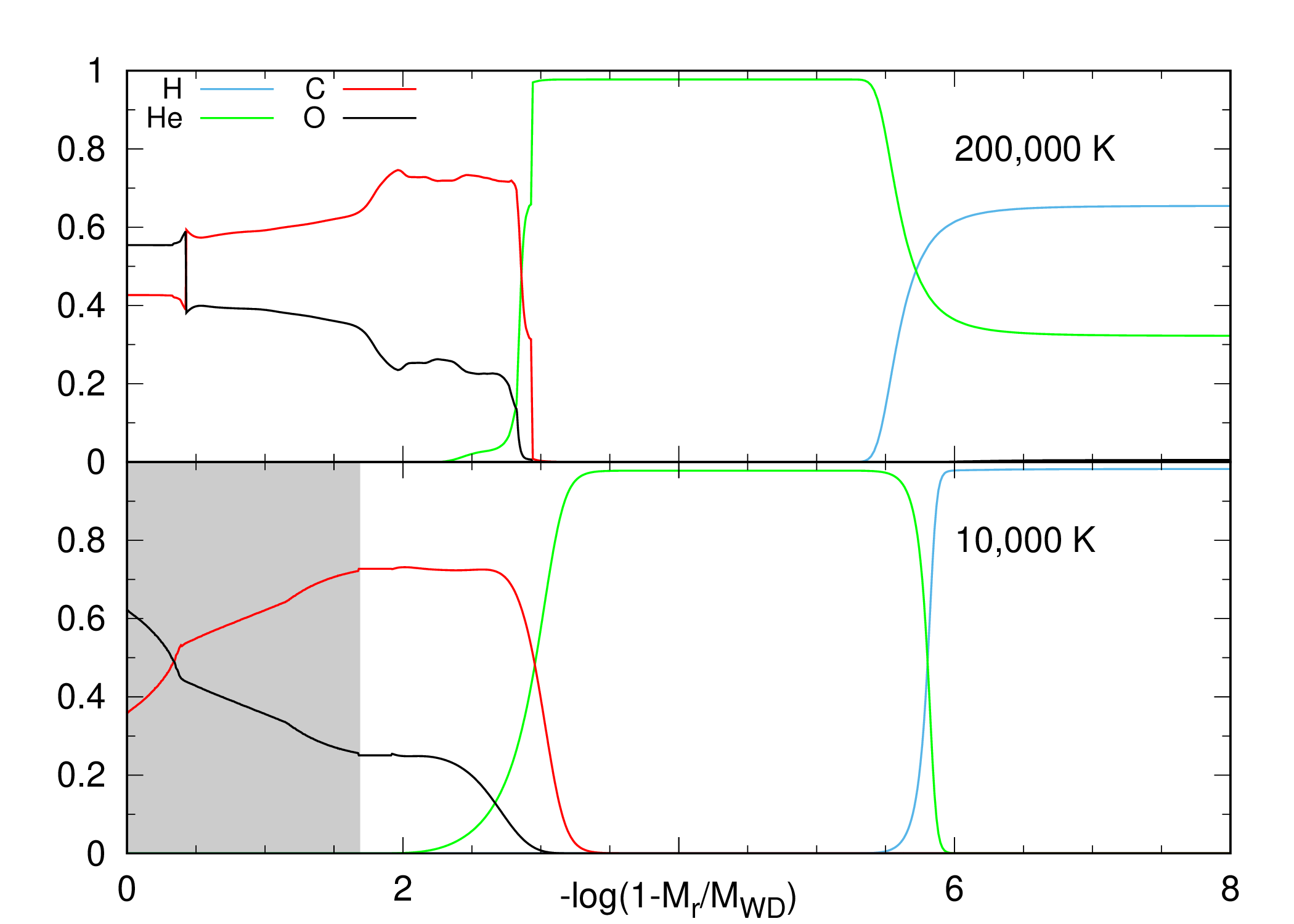}
  \caption{Chemical profiles for the most abundant species for the 1.29 $M_{\odot}$ CO-core UM WD at hot-WD stage (upper panel) and at the red edge of the ZZ Ceti instability strip (lower panel). The core crystallization goes from 90 to 98\% within the instability strip.}
\label{fig:129-CO-evol}
\end{figure}

\begin{figure}
  \includegraphics[width=0.9\columnwidth]{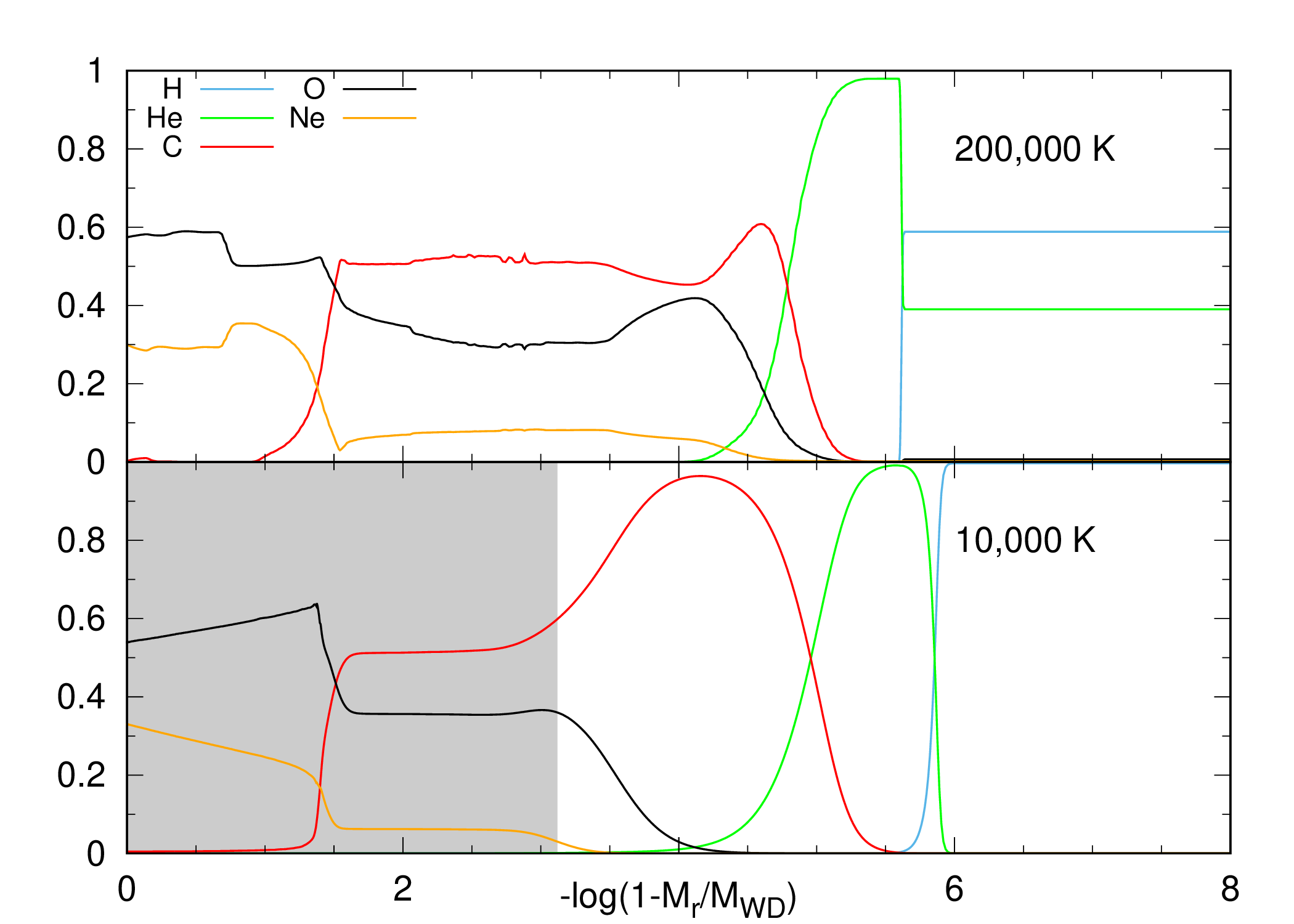}
  \caption{Same as Fig. \ref{fig:129-CO-evol} but for the 1.29 $M_{\odot}$ ONe-core UM WD. The star crosses the instability strip with a core in a solid state almost entirely.}
\label{fig:129-ONe-evol}
\end{figure}

Figs. \ref{fig:129-CO-evol} and \ref{fig:129-ONe-evol}  show the internal chemical structure of our $1.29\ M_{\odot}$ ultra-massive WD models with CO- and ONe-core, respectively, at two distinct evolutionary stages.
The upper panels display the fractional mass abundances of the main chemical species ($\rm ^1H,^4He, ^{12}C, ^{16}O, ^{20}Ne$) at the onset of the cooling track ($T_{\text{eff}} = 200,000 \text{ K}$). At this hot stage, the core chemical profiles show irregular and sharp features resulting from the prior nuclear burning history and physical processes that shape the inner chemical structure, while the outermost layers exhibit the initial mixed H/He composition. 
The lower panel depicts the same model once they have gone through all the cooling sequence, at the red edge of the ZZ Ceti instability strip ($T_{\text{eff}} = 10,000 \text{ K}$). 
By comparing both panels, the evolutionary processes acting during the cooling phase become evident. In the outer layers, the impact of diffusion and gravitational settling results in a pure hydrogen envelope and a underlying helium mantle.
In the deep interior of the models, three main physical mechanisms shape the chemical distribution the WD cooling track. 
Core mixing during the pre-WD and early cooling stages leads to a homogenization of chemical species. Element diffusion operates over the majority of the WD lifetime, modifying the chemical transitions and forming not only a stratified H-rich envelope, but also smoothing these profiles further impacting the computation of the Brunt-V\"ais\"al\"a frequency (see next sections). Finally, deep in the interior, the gray shaded region indicates the extent of core crystallization. The change in the inner $^{12}$C and $^{16}$O ($^{16}$O and $^{20}$Ne)  distributions compared to the hot model, show the $^{16}$O ($^{20}$Ne) enhancement at the center due to chemical redistribution induced by phase separation upon crystallization.

At the ZZ Ceti stage, the structure is characterized by well-defined layers, resulting from the interplay of the different physical processes during WD cooling. In the case of the CO-core WD (lower panel of Fig. \ref{fig:129-CO-evol}), the structure comprises a CO-core, surrounded by a layer of $^{16}$O and $^{12}$C. At the base of the He-buffer, there is a sharp triple interface where $^{4}$He, $^{12}$C, and $^{16}$O coexist. Because of the larger He content, this chemical interface is located deeper than in the ONe-core model. The latter model contains an additional triple interface followed by a layer at the top of the core where $^{20}$Ne, $^{16}$O, and $^{12}$C coexist. 
Because the Coulombian diffusion of ions is more important for higher mass, these models develop an almost pure $^{12}$C layer beneath the He buffer.

\subsection{Crystallization}

The evolution of all of our ultra-massive WD sequences was computed from high luminosities down to the red edge of the ZZ Ceti instability strip. The main energy contributions to the evolution of the WD come from gravothermal energy (acting throughout WD cooling), neutrino emission (at early stages, decreasing), latent heat, and gravitational energy release from the crystallization onset \citep{2019A&A...625A..87C,2022MNRAS.511.5198C}.

 As the core starts to crystallize, the crystallized region will be enriched with $^{20}$Ne ($^{16}$O) and the liquid overlying the crystallized region will have higher $^{16}$O ($^{12}$C) abundances, for ONe(CO)-core WDs.
 As a consequence, the region above the crystallized core will become Rayleigh-Taylor unstable, which leads to a
rehomogenization of the chemical profiles. This chemical
rehomogenization was computed as in \cite{1999ApJ...525..482M,1997ApJ...486..413S,2005A&A...429..277C,2019A&A...621A.100D, 2021A&A...646A..30A} , taking into account phase diagram for
 $^{16}$O/$^{20}$Ne and $^{12}$C/$^{16}$O mixtures. 
The mixing scheme can be summarized as follows: first,
 we consider a crystallized $^{20}$Ne ($^{16}$O) layer, and then we evaluate whether
the innermost fluid shell has a higher $^{16}$O ($^{12}$C) abundance than the
layer above it.  If this condition is met, both fluid layers are mixed, and the process is repeated for the next layer up. The process stops when further
mixing no longer decreases the $^{20}$Ne ($^{16}$O) content of the fluid between this point and the crystallization boundary. This process is repeated for each step as the crystallization front advances.

One of the most important differences between CO- and ONe-core WD sequences lies in their thermal evolution and crystallization behaviour. Because the crystallization temperature of the ONe mixture is higher than that of the CO mixture, ONe-core models reach the onset of crystallization at higher luminosities and effective temperatures than CO models of similar mass. Because of the nature of the phase diagrams, which considers only two components, the minor elements such as $^{12}$C, $^{23}$Na, and $^{24}$Mg in the case of ONe-core WDs, are treated as inert during the crystallization process. 

\begin{figure}
  \includegraphics[width=\columnwidth]{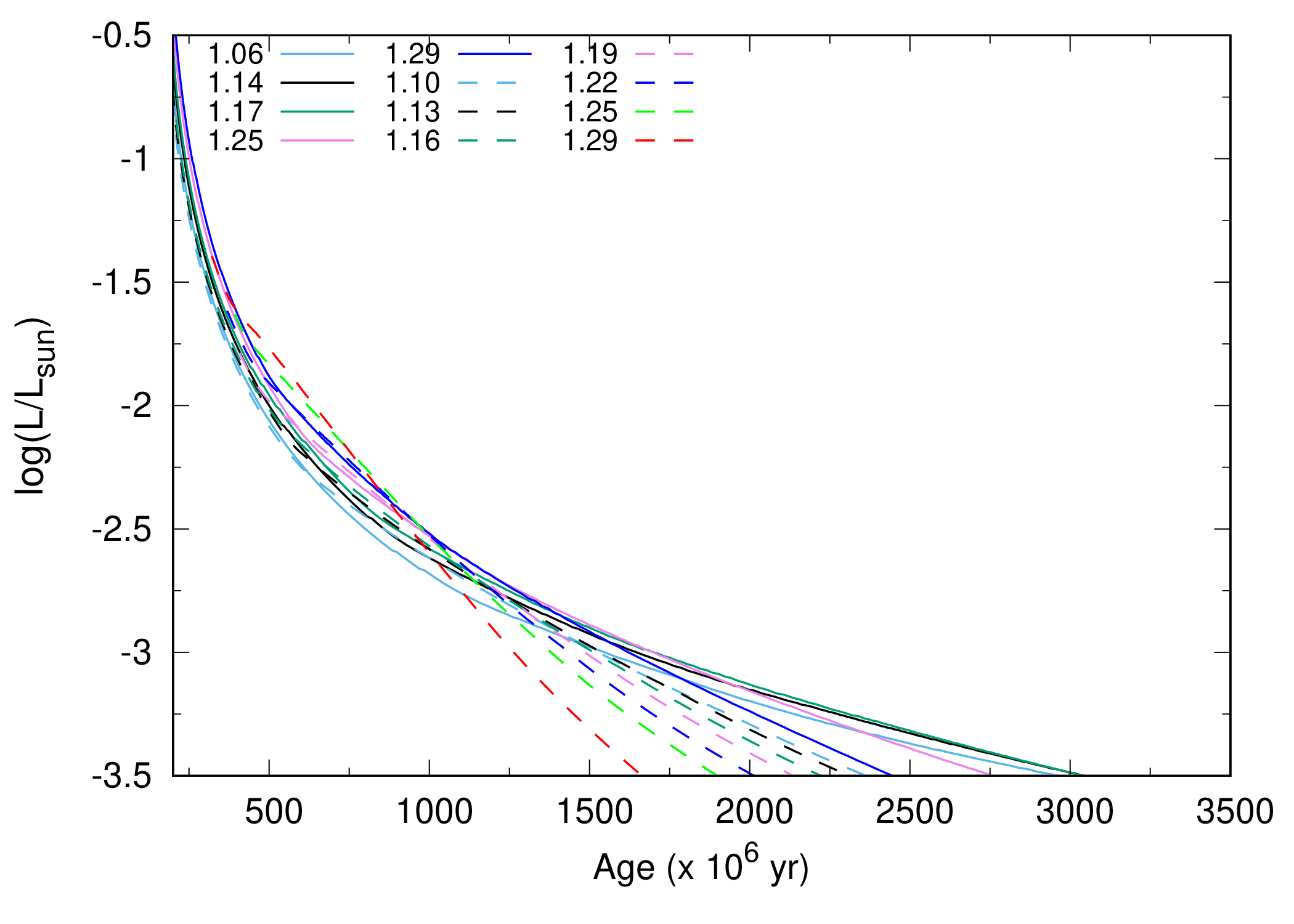}
  \caption{Cooling of the different canonical models for both CO- (solid lines) and ONe-core (dashed lines) compositions.}
  \label{fig:cooling}
\end{figure}

As stated in section \ref{sect:cryst}, with the crystallization process two additional energy sources appear. First is the release of latent heat due to the change of state of matter. Second is a phase separation of the elements occurs upon crystallization, releasing gravitational energy.
The release of latent heat and gravitational energy during phase separation provides a significant energy source that delays the WD's cooling \citep{1997ApJ...485..308I,2019A&A...625A..87C}. In Fig. \ref{fig:cooling}, we plot the cooling sequences as a function of age, for all our canonical sequences. 
During the whole WD evolution, gravothermal energy is the dominant energy source
of the star. At the early stages of evolution, the cooling rates are relatively similar for both core compositions, primarily governed by neutrino cooling.
As the WD cools, with the consequent decrease of the core temperature, neutrino emission ceases. 
 Once crystallization starts at the center of the WD, the
release of latent heat and gravitational energy due to phase separation becomes evident. The earlier onset of crystallization in ONe models means they experience this cooling delay earlier in their evolution compared to CO-core WDs. 
As can be appreciated, ONe-core models evolve faster than CO-core models. As pointed out in \cite{2022MNRAS.511.5198C}, this is because ONe models have lower thermal
content. 
For ONe compositions, the release of latent heat occurs earlier, and the subsequent entry into the Debye regime, leading to a much more rapid drop in luminosity for the ONe sequences. 

Our results are consistent with previous works \citep{2019A&A...625A..87C, 2022MNRAS.511.5198C}, indicating that high-mass WDs evolve more slowly at high luminosities, but this trend is reversed in the low-luminosity regime, where the larger the mass, the faster the cooling. The short cooling timescales observed in the most massive sequences are a consequence of their higher characteristic densities, which trigger the onset of the Debye regime at higher luminosities.

\begin{figure}
  \includegraphics[width=\columnwidth]{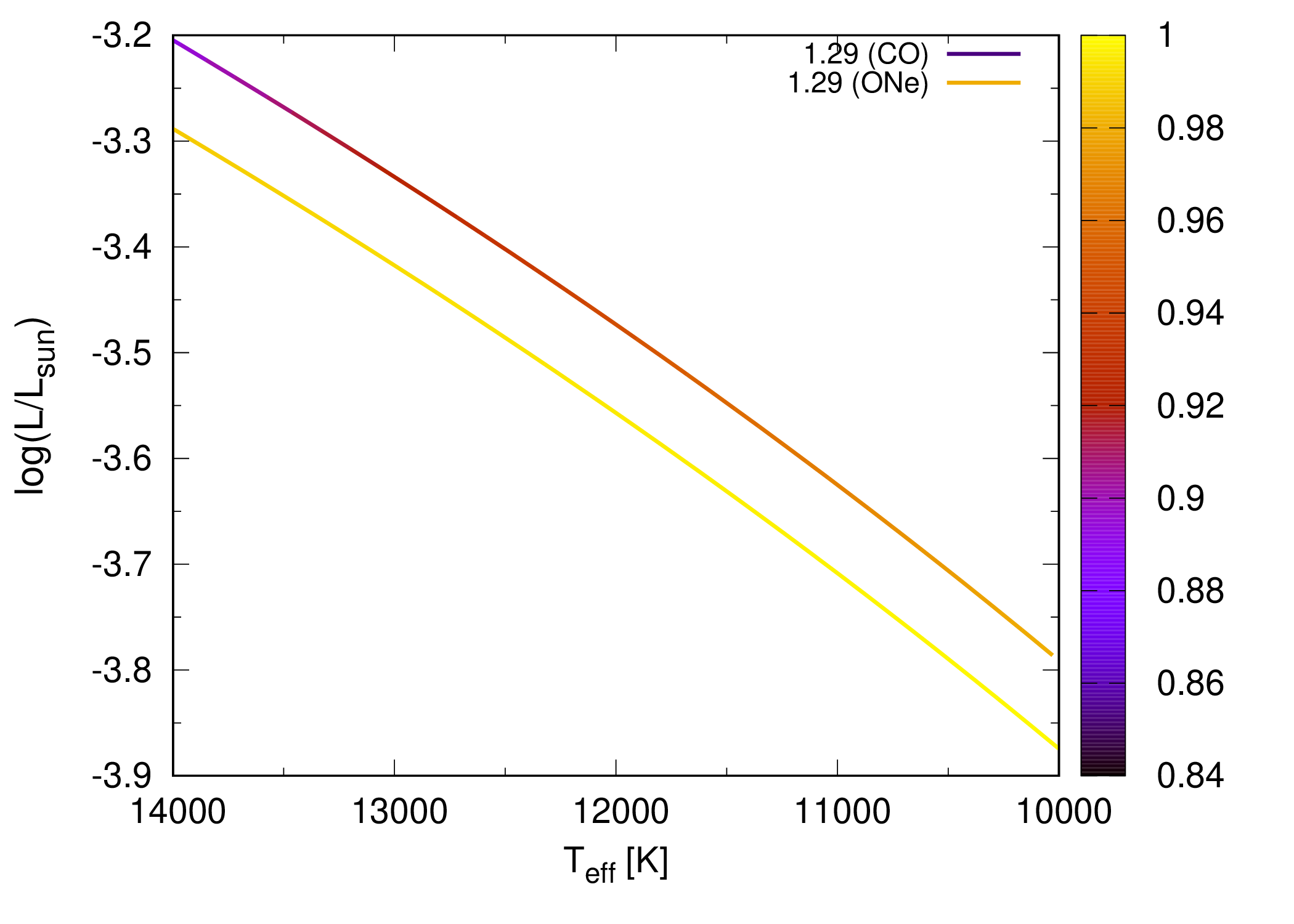}
  \caption{Hertzsprung-Russell diagram for the 1.29 M$_{\odot}$ CO- and ONe-core models together with the evolution of the size of the crystallized core (color bar) in the vicinity of the ZZ Ceti instability strip.}
\label{fig:129-crist}
\end{figure}

In Fig. \ref{fig:129-crist} we show the Hertzsprung-Russell diagram for the most massive (1.29 $M_{\odot}$) CO- and ONe-core models as they enter the region of the ZZ Ceti instability strip ($\sim 13\, 500$K). The color code indicates the mass fraction of the crystallized core. ONe-core models are more compact than their counterparts, and consequently, their radii are smaller, showing lower luminosities.
The color gradient highlights a notable contrast in the crystallization degree of the core, which is crucial for asteroseismic analysis.
The ONe-core model enters and exits the ZZ Ceti instability strip almost entirely solid with more than $\sim$ 99\% of its core crystallized. This contrasts with the CO-core model, whose crystallized core grows from 90 to 98\% over the same range of effective temperature. 
For the less massive models, the differences in the size of the crystallized core are more notable. For example, when comparing the 1.14 (CO) and 1.13 $M_{\odot}$ (ONe) models, they show 37 and 83\% of their core crystallized just before entering the instability strip. As the models evolve, this difference of 46\% reduces to 20\% by the time they exit the pulsating region.
These appreciable differences in the size of the solid core significantly modifies the resonant cavity available for the propagation of g-modes, providing a distinct observational signature that can be exploited to distinguish core compositions via asteroseismology.

In Table \ref{tab:crist} we show the percentage of crystallized mass of the different models for selected effective temperatures. By the time the sequences reach the instability strip, ONe-core models have more than 80\% of their mass in solid state. When comparing models of similar mass and effective temperature but different composition, differences in crystallized mass can be as high as 50\%. In terms of the evolution of the degree of crystallization, a 1.29$M_{\odot}$ CO-core model behaves similarly to a 1.16$M_{\odot}$ ONe-core model.

\begin{table*}[h]
\caption{Percentage of crystallized mass ($M_{cr}$) for the CO- and ONe-core UM WDs, for selected effective temperatures.}

\begin{tabular}{llllllllllllll}

\hline
\hline
$T_{\rm eff}$ [K]&&&&&&& $M_{cr}$&&&&&&\\
\hline
& &&&CO &&&|&&& ONe &&&\\
\cline{2-14}

&&1.05&1.14&1.17&1.25&1.29&1.10&1.13&1.16&1.19&1.22&1.25&1.29 \\
\cline{2-14}

14\, 000 && 1 & 32 &45  & 75 & 88 & 80 & 81 & 87 &90  &94  & 96 & 98 \\
 13\, 500&& 6 & 37 & 50 &  78&  90& 83 &  83&  89&  91&  95&  97& 99 \\
13\, 000 && 13 & 43& 55 &  81&  91& 86 &  86&  91&  92&  96&  97&  99\\
12\, 500 && 19 & 48 & 61 &  84&  93& 88 &  88&  93&  94&  96&  98&  99\\
12\, 000 && 26 & 54 &  65&  87&  94&  90&  91&  94  & 95 &  97&  98& 99 \\
11\, 500 && 34 & 61 &  70&  89&  95&  92&  92&  95&  96&  98&  99& 99\\
11\, 000& & 40 & 66 & 75 &  91&  96&  93&  94&  96&  97&  98&   99& 99\\
10\, 500& & 46&  71&  79&  93&  97& 95 &  95&  97&  98&  99&   99& 99\\
10\, 000& & 53&  76&  83&  94&  98&  96&  96&  98&  98&  99&   99& 99\\
\hline
\end{tabular}
\label{tab:crist}
\end{table*}

\section{Pulsation properties}
\label{sect:pulsation}

The computation of the pulsation properties for all our ultra-massive pulsating DA WD models was performed using the {\tt LP-PUL} pulsation code  
previously employed in the study of the properties of ultra-massive WD models \citep{2019A&A...621A.100D, 2022A&A...659A.150D, 2024ApJ...975..259D} and used to perform asteroseismic studies of ZZ Ceti stars \citep{2019A&A...632A.119C,2023MNRAS.522.2181K, 2023MNRAS.526.2846U,2025ApJ...988...32C, 2026A&A...707A..47B}, including non ultra-massive objects.

\begin{figure}
  \includegraphics[width=\columnwidth]{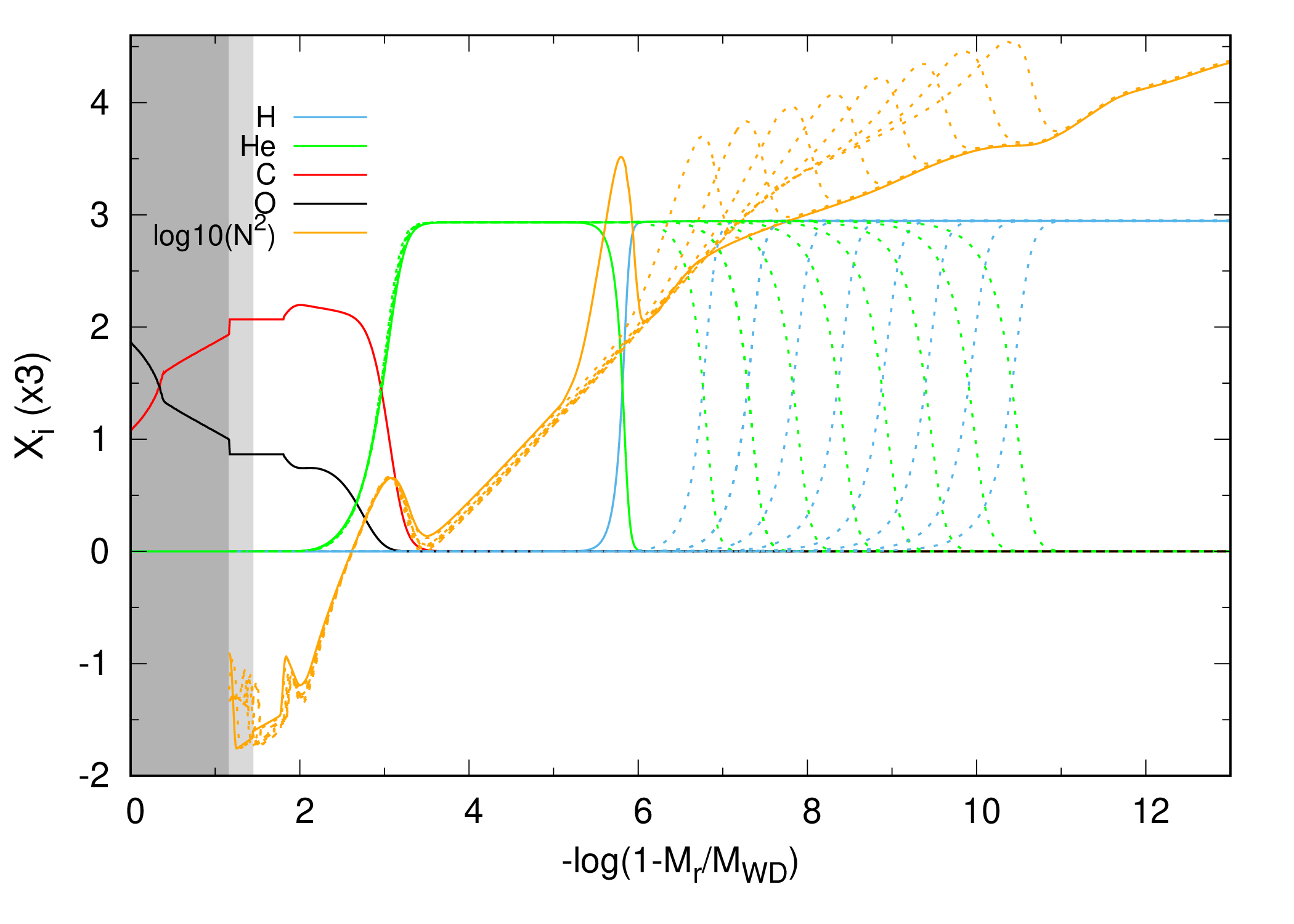}
  \caption{Chemical profiles for the most abundant species (scaled by a factor of 3 for clarity) and the logarithm of the squared Brunt-Väisälä frequency across the 1.29 M$_{\odot}$ CO-core model. The H- and He-content and the Brunt-Väisälä frequency associated with the models of lower H-content are shown with dashed lines. The darkest (lightest) grey region reflects the mass of the crystallized core for the canonical (lowest H-content) model.}
\label{fig:129-CO-env}
\end{figure}

\begin{figure}
  \includegraphics[width=\columnwidth]{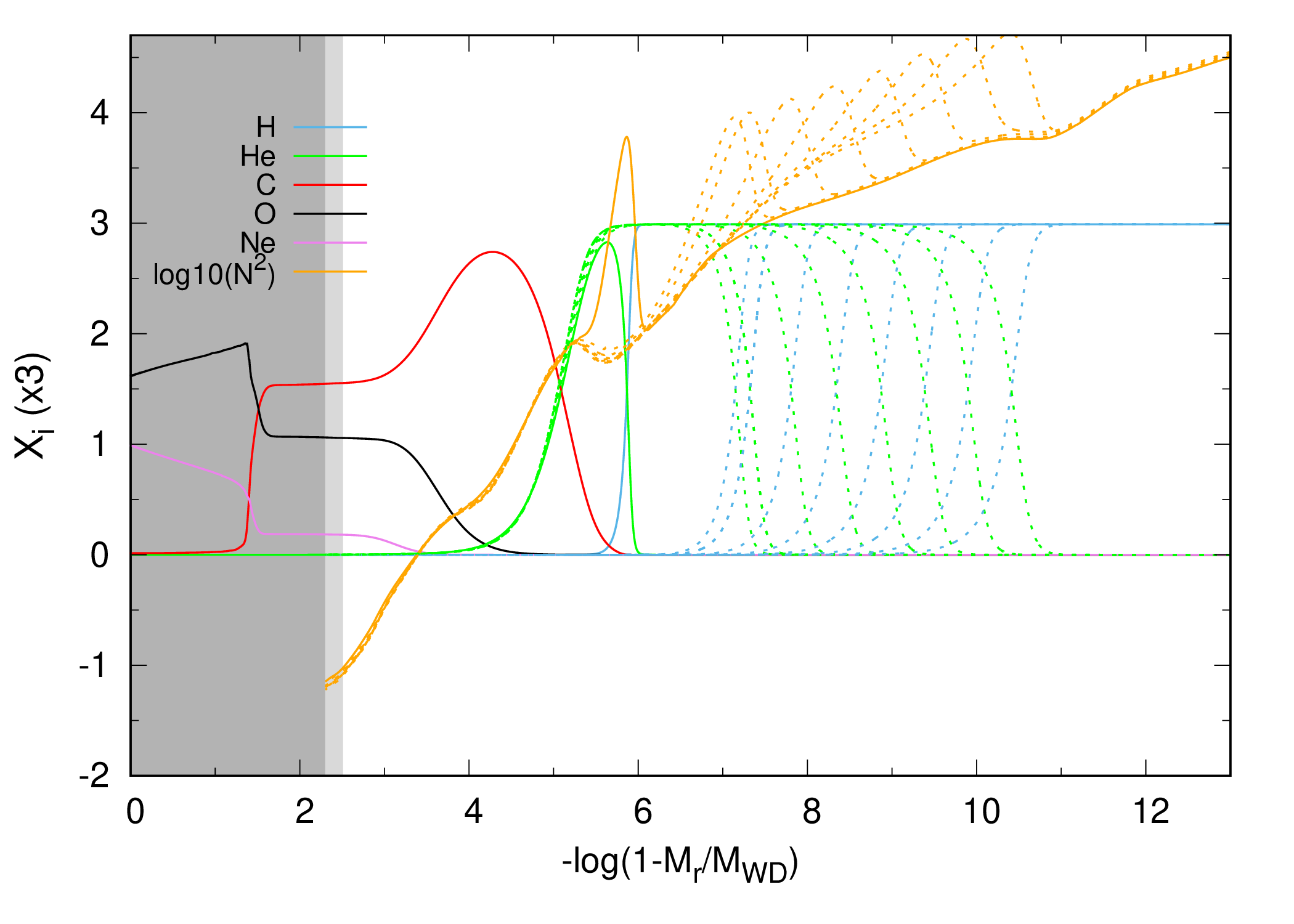}
  \caption{Same as Fig. \ref{fig:129-CO-env} but for the 1.29$M_{\odot}$ ONe-core model.}
\label{fig:129-ONe-env}
\end{figure}

The differences found in the size of the crystallized portion of the cores as well as in their chemical structure are expected to leave their imprint on the $g$-mode pulsations of ZZ Ceti stars. Both period spectrum and mode-trapping properties strongly depend on the value of the Brunt-V\"ais\"al\"a frequency,  which is the characteristic frequency of $g$-modes, across the interior of the star. This quantity depends on the chemical structure of the model \citep{2010A&ARv..18..471A, 2019A&A...621A.100D}, and any change perceived in the chemical profiles translates into changes in the pulsational properties of WDs, thus providing a powerful tool to disentangle the composition of pulsating WDs.

The chemical profiles of the models at the instability strip stage are strongly eroded by the diffusion of elements that acted during the whole cooling path. As a result, the gradients of the chemical composition are noticeably smoothed, and with them the shape of the Brunt-V\"ais\"al\"a frequency.  In Figs. \ref{fig:129-CO-env} and \ref{fig:129-ONe-env} we show the most abundant chemical elements for a 1.29$M_{\odot}$ canonical model in terms of the outer mass fraction, resulting from the different evolutionary scenarios, at $T_{\rm eff} \sim 12\, 000$ K. There, we also plot the H- and He-content for the different thicknesses of the H-envelope considered for all our models, from the canonical (thickest, solid line) to the thinnest (dashed line), together with the run of the logarithm of the corresponding squared Brunt-V\"ais\"al\"a frequency. The grey area corresponds to the portion of the crystallized core, where our approximation indicates that the eigenfunctions of the $g$-modes cannot penetrate. This means that the propagation region of the modes is restricted to the fluid zone between the edge of the crystallized core and the surface of the WD, and that any chemical feature inside the core has no effect on the pulsating properties. 
Different hydrogen content in the models leads to different cooling times and crystallization degrees, with those with higher H-content being less crystallized at the same temperature. At $T_{\rm eff}$ $\sim 12\, 000$ K, we found that the portion of crystallized core can vary 9\% at most and is depicted with the different grey shades.

In all the evolutionary sequences, the redistribution of the chemical elements due to phase separation is evident inside the crystallized core. For the CO-core, the chemical rehomogenization region on top of the core can be seen as a plateau of $^{12}$C and $^{16}$O, which is not appreciated in the ONe-core model because the chemical redistribution from the phase separation process has finished at this temperature.
 Because the Brunt-V\"ais\"al\"a frequency is highly sensitive to chemical gradients, the $N^{2}$ profile exhibits prominent peaks precisely
at the base of the pure H layer, where the $^1$H-$^4$He transition is located (at $\rm log(1-M_r/M_{\star}) \sim -6$  for the canonical model) and at the base of the He-buffer, where three species coexist. As the total H mass decreases, the He-H chemical interface systematically shifts toward the outermost layers, and in consequence also the outer peak of the Brunt-V\"ais\"al\"a frequency.

These localized maxima are critical as they act as mode-trapping cavities for stellar pulsations. Mode trapping can be detected by analyzing the period-spacing diagram and searching for separations between consecutive periods that deviate from the mean period spacing. Finally, for the less crystallized models, there exist two additional and less important sharp peaks in the Brunt-V\"ais\"al\"a frequency related to the borders of both the crystallized core and the rehomogenized region.

\begin{figure}
  \includegraphics[width=\columnwidth]{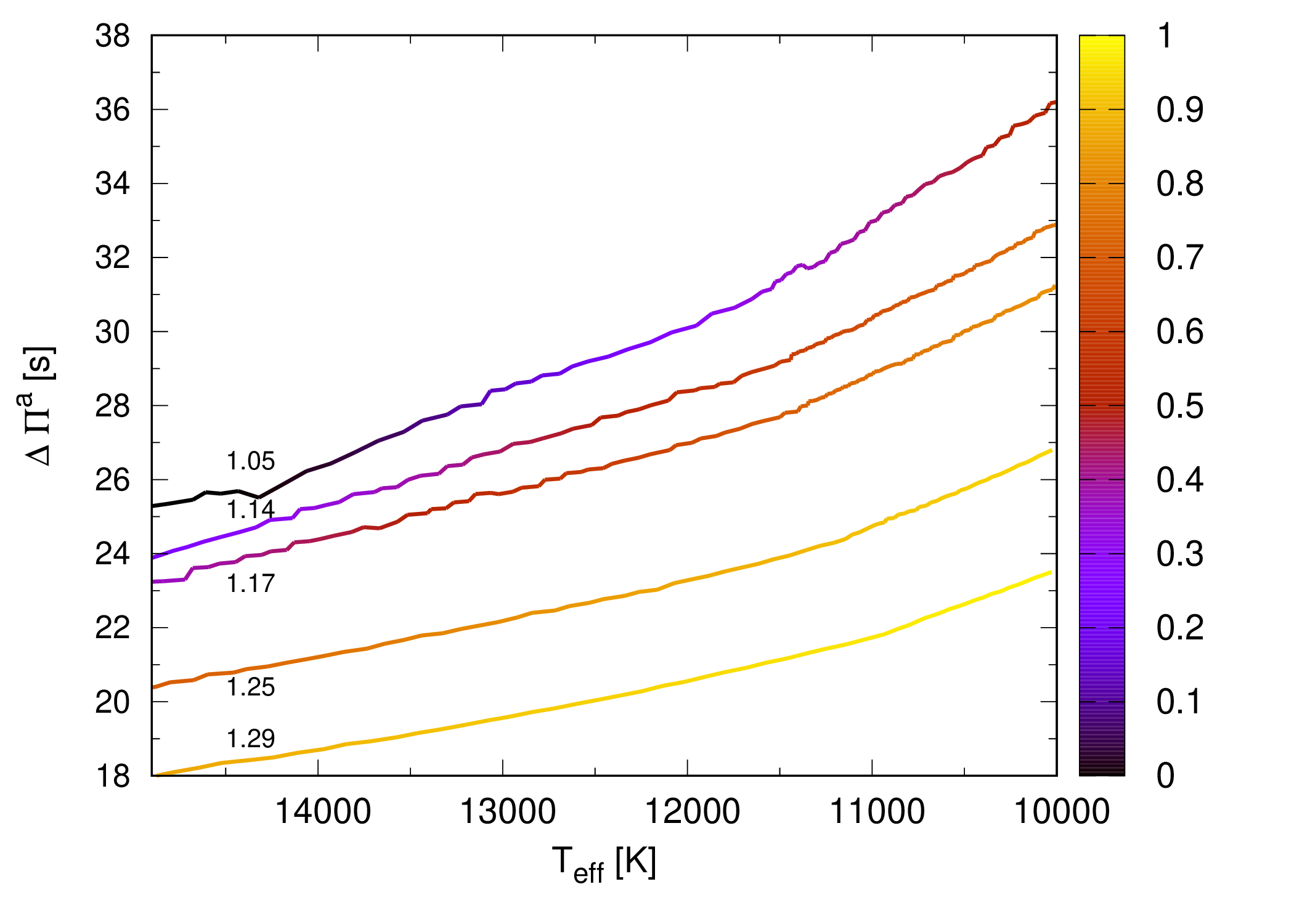}
  \caption{Asymptotic period spacing ($\Delta \Pi^a$) for dipole modes ($\ell=1$) as
a function of $T_{\rm eff}$ for the CO-core canonical evolutionary sequences with masses 1.05, 1.14, 1.17, 1.25, and 1.29 $M_{\odot}$. The color palette reflects the fraction of crystallized mass. }
\label{fig:DP-CO}
\end{figure}

\begin{figure}
  \includegraphics[width=\columnwidth]{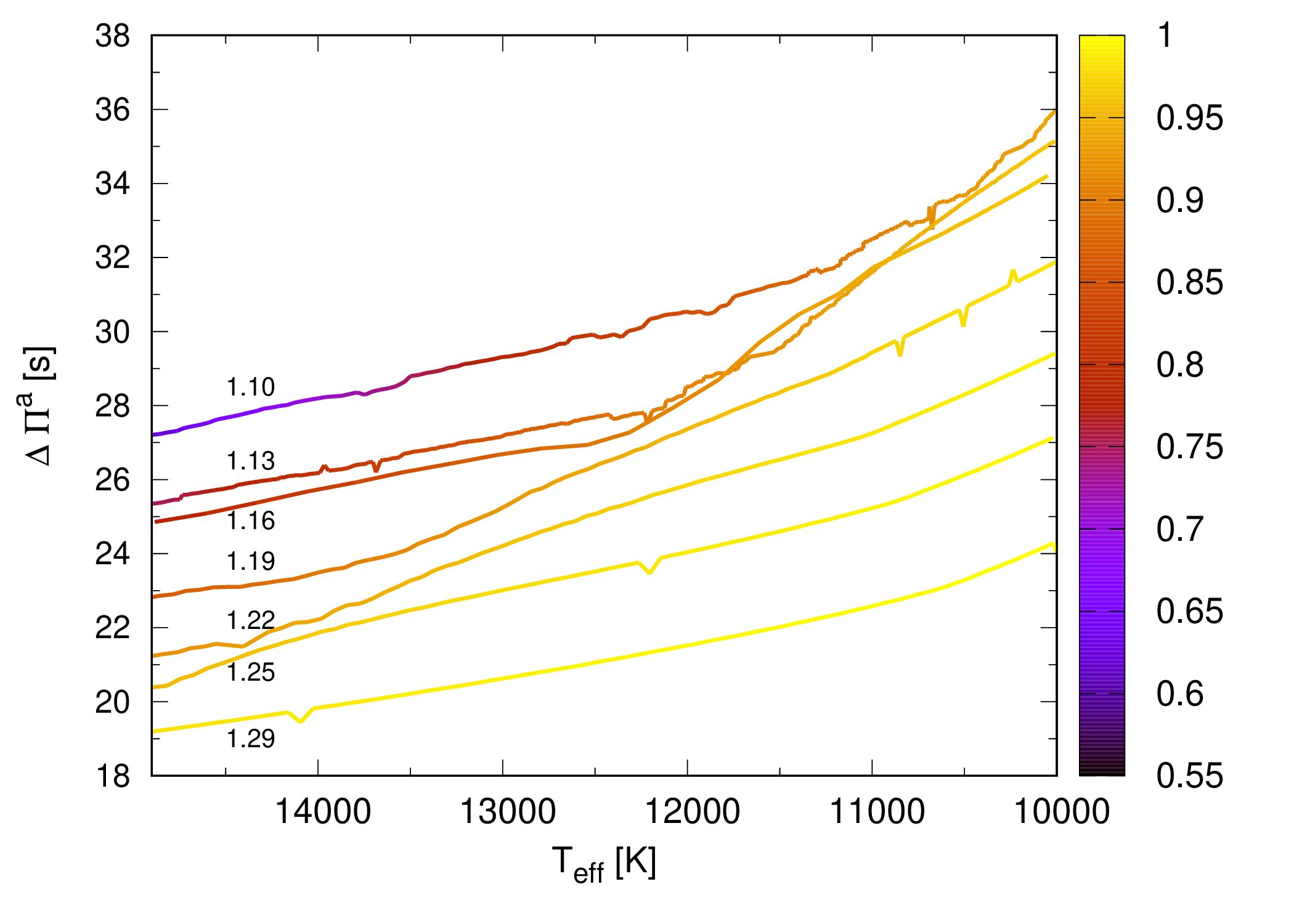}
  \caption{Same as Fig. \ref{fig:DP-CO} but for the 1.10, 1.13, 1.16, 1.19, 1.22, 1.25 and 1.29$M_{\odot}$ ONe-core evolutionary sequences.}
\label{fig:DP-ONe}
\end{figure}

In Figs. \ref{fig:DP-CO} and \ref{fig:DP-ONe} we show the 
asymptotic period spacing ($\Delta \Pi^a$) for $\ell=1$ modes in terms of the effective temperature for all our CO- and ONe-core WD canonical evolutionary sequences.  As mass and/or $T_{\rm eff}$ decrease, the asymptotic period spacing increases (see Eqs. \ref{aps}, \ref{p0}, and \ref{bv}). 
This results from the dependence $N \propto g$ (Eq. \ref{bv}, where $g$ is the local gravity ($g \propto M_{\star}/R^2_{\star}$), the lower the mass, the higher the value of  $\Delta \Pi^a$. On the other hand, the higher values of $\Delta \Pi^a$ for lower $T_{\rm eff}$ result from the dependence $N \propto \sqrt{\chi_T}$ (Eq. \ref{bv}, with $ \chi_ T\rightarrow 0$ for increasing electronic degeneracy ($T\rightarrow 0$).
Furthermore, when a fraction of the WD core is crystallized, the lower limit of the integral in Eq. (\ref{p0}) matches with the radius of the crystallization front ($r_1= r_{\rm c}$), which is moving outward as
the star cools down, and the fraction of crystallized mass
increases. As a result, the value of the integral in Eq.( \ref{p0}) decreases, leading to an increase in the asymptotic period spacing (Eq. \ref{aps}) and the individual periods. For some sequences, there is a steep change in the 
 slope of the curves of $\Delta
\Pi_{\ell}^{\rm a}$ at certain effective temperatures. This is due to the advance of the crystallization front that surpasses the position of the interface of $^{12}$C and $^{16}$O  (and $^{20}$Ne for ONe-core models) \citep{2019A&A...621A.100D}. With this, the bump in the
Brunt–Väisälä frequency associated with this interface lies inside the crystallized region, so from Eq.\ref{p0}, the integral decreases
abruptly with the consequent growth of the asymptotic period spacing (Eq. \ref{aps}).

\begin{figure}
  \includegraphics[width=\columnwidth]{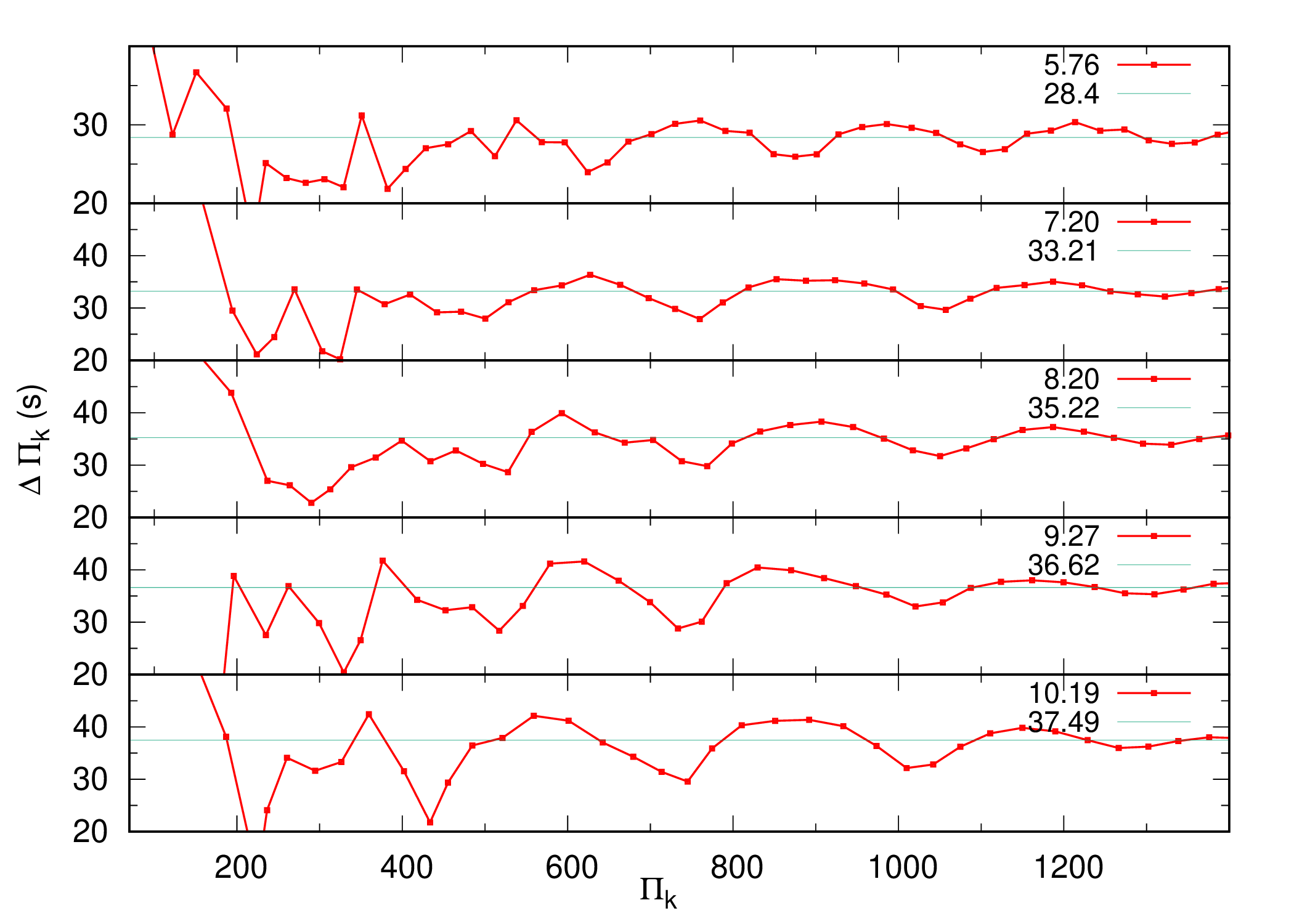}
  \caption{Distribution of the forward period spacing ($\Delta \Pi_k$, red solid line with dots) in terms of the pulsation periods ($\Pi_k$) for a 1.14$M_{\odot}$ WD CO-core model for different H-content at $12\, 000$ K. Horizontal lines correspond to the value of the asymptotic period spacing ($\Delta \Pi^a$, green solid line).}
\label{fig:114DP-CO}
\end{figure}

\begin{figure}
  \includegraphics[width=\columnwidth]{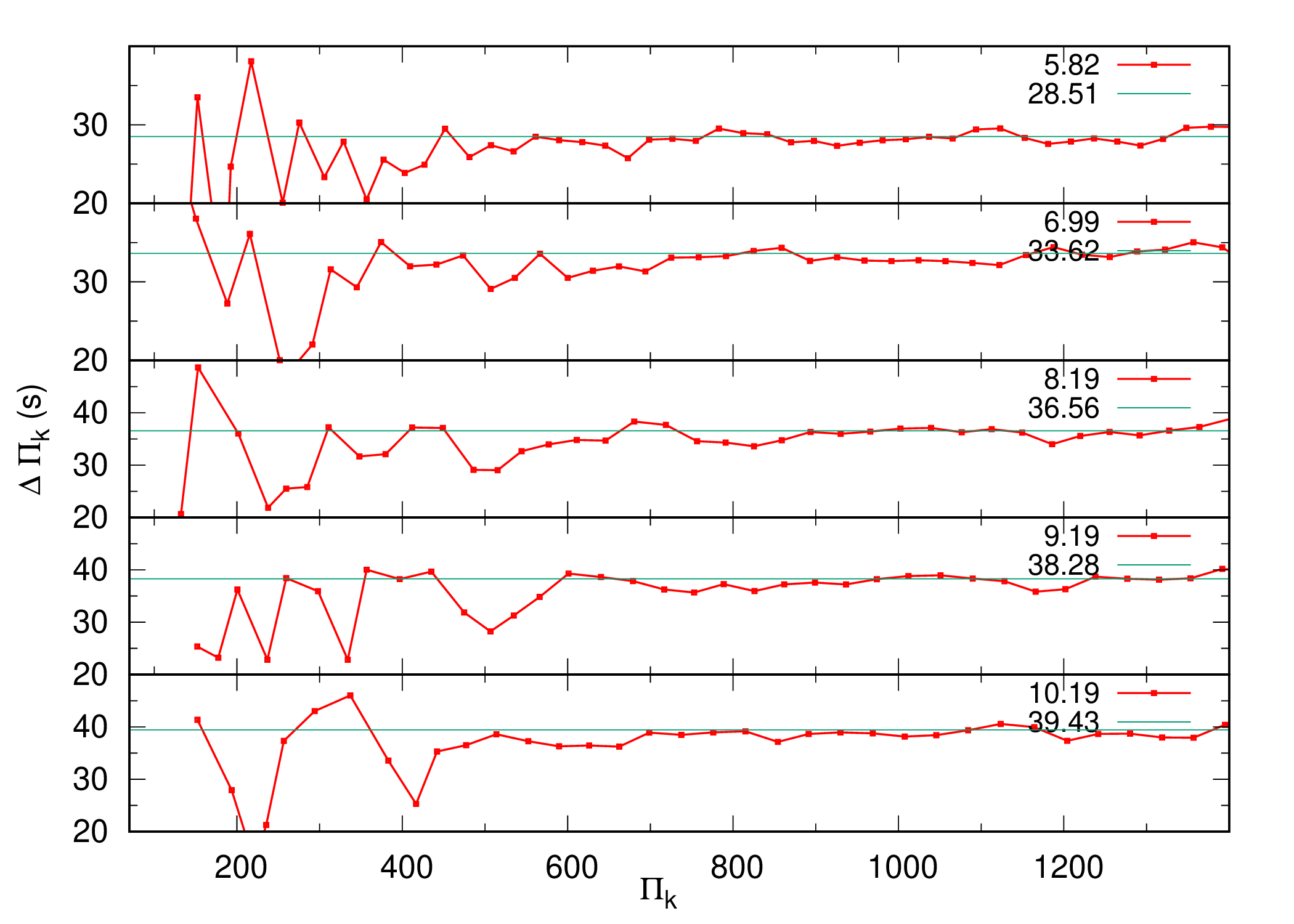}
  \caption{Same as Fig. \ref{fig:114DP-CO} but for a 1.13$M_{\odot}$ ONe-core WD.}
\label{fig:113DP-ONe}
\end{figure}

For the comparison of the pulsation properties, we computed the forward period spacing ($\Delta \Pi_k=\Pi_{k+1}-\Pi_k$), a quantity frequently used in asteroseismic analyses, that reflects the mode-trapping features of the models.
Figs. \ref{fig:114DP-CO} and \ref{fig:113DP-ONe} show the distribution of the period spacing ($\Delta \Pi_k$) in terms of the pulsation periods ($\Pi_k$) of dipole modes for a 1.14 and 1.13 CO- and ONe-core models, respectively. The figure shows five panels representing the period spacing computed for selected masses of the H-envelope (decreasing from top to bottom, labeled by $\rm -log(M_{H}/M_{WD})$), along with their asymptotic period spacing (green horizontal line). As expected for WD models with stratified compositions, the period spacing distribution shows prominent oscillatory behaviour around the asymptotic value, caused by mode trapping.
Two main features are evident from the figure: first, the asymptotic period spacing increases as the hydrogen layer becomes thinner. Second, the amplitude of mode trapping oscillations is more pronounced for periods $\lesssim 600$ s, and then starts to converge to the asymptotic value.

To compare the distribution of the period spacing for models with different core compositions, we select the models with the largest H-content from Figs. \ref{fig:114DP-CO} and \ref{fig:113DP-ONe} (top panels). 
Each model has 56 and 90\% of their core crystallized, respectively. This directly affects the distribution of period spacing because the resonance cavity varies. For both models, low radial order modes are characterized by strong maxima and minima that depart from a constant separation and in the long-period regime, the maxima and minima are less pronounced and converge to the asymptotic period spacing. Particularly, for the ONe-core model, the long-period regime is characterized by period spacings closer to the asymptotic period spacing, and results from the highly crystallized core.
The differences found in the period spacing distribution, such as the amplitude of the maxima and minima and the trapping cycle, make it theoretically possible to distinguish the inner composition if a complete pulsation spectrum of the observed star is obtained. 

\begin{figure}
  \includegraphics[width=\columnwidth]{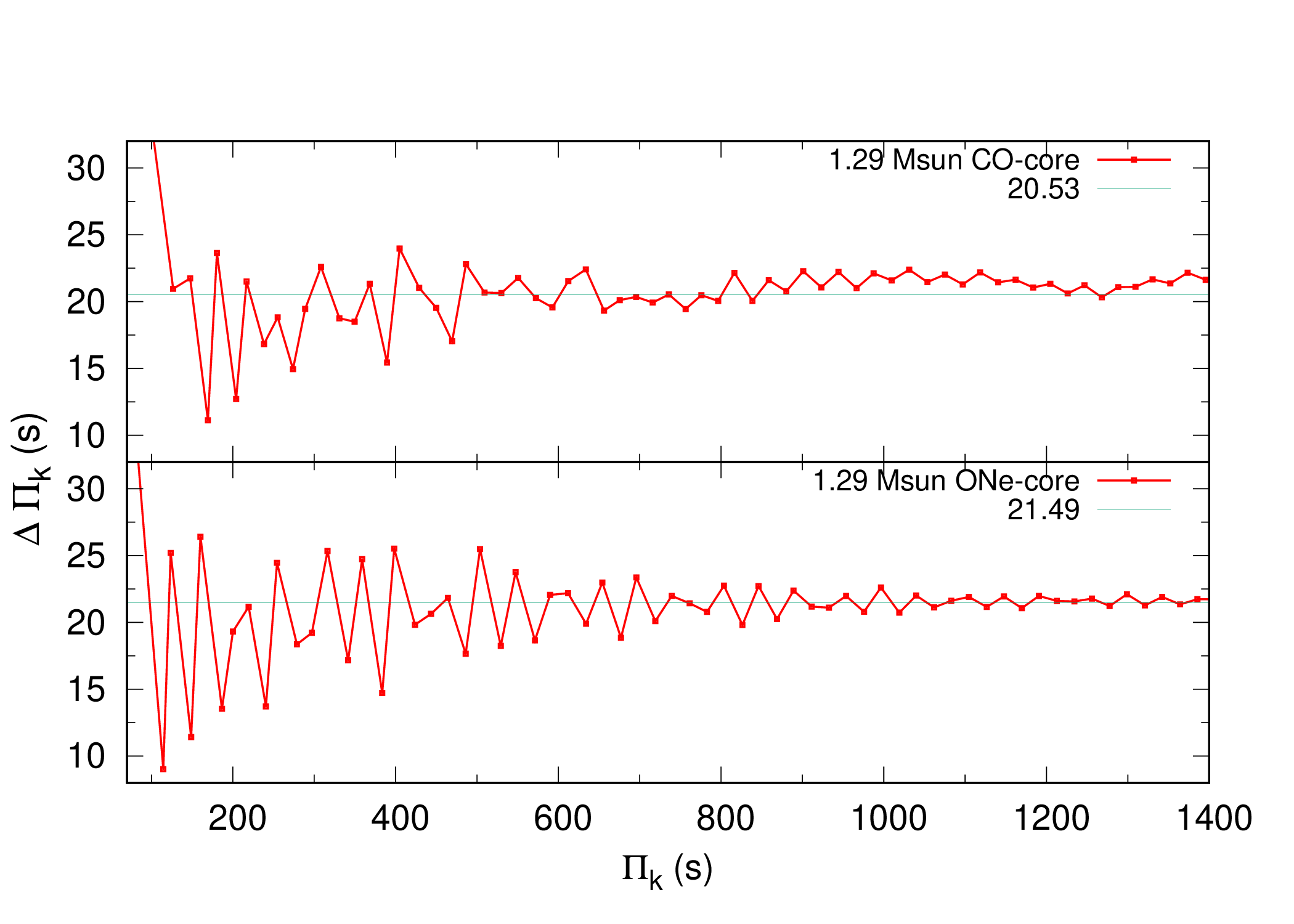}
  \caption{Forward period spacing distribution for the 1.29$M_{\odot}$ CO- and ONe-core canonical models at $T_{eff}~12\,000$ K (red solid lines with dots) and the asymptotic period spacing (green solid line).}
\label{fig:129DP}
\end{figure}

However, this contrasts with the most massive scenario. Because of the high degree of crystallization found in more massive WDs, regardless of the core composition, the period spacing distribution from the different models is practically indistinguishable. As seen in Fig. \ref{fig:129DP}, where we show the distribution of period spacing for $1.29M_{\odot}$ models for both compositions, there are no substantial differences that allow one model to be differentiated from the other using the period spacing method.

Another tool available for the characterization of stellar compositions 
is the period-to-period fit analysis. As the pulsation pattern
exhibited by the star serves as a fingerprint of the star in such a way that different stellar structures will show different individual pulsation periods, a comprehensive analysis of the individual periods detected in a target ultra-massive WD could allow us to infer its composition, regardless of the degree of core crystallization \citep{2019A&A...632A.119C, 2023MNRAS.522.2181K, 2025ApJ...988...32C}. The period-to-period fit serves as a robust asteroseismic tool, enabling the precise determination of internal stellar structure by directly matching observed pulsation periods with those derived from theoretical evolutionary models.

\section{Summary and conclusions}  
\label{sect:conclusions}

In this work, we present two extended grids of models representative of ultra-massive DA white dwarfs with CO- and ONe-core compositions, specifically computed for application to asteroseismological studies. These sequences are characterized by stellar masses $1.05\leq M_{\rm WD}/M_{\odot}\leq 1.29$ and $1.10\leq M_{\rm WD}/M_{\odot}\leq 1.29$ for CO- and ONe-core compositions, respectively. Regarding the H-content, the adopted values vary between $6\times 10^{-11}\lesssim M_{H}/M_{\star}\lesssim 1.4\times 10 ^{-6}$.

These evolutionary sequences were computed from the hot-WD stage, down to the red edge of the ZZ Ceti instability strip, with a self-consistent treatment of the physical processes that modify the chemical and thermal structure, such as the Coulombian diffusion of ions and phase separation during core crystallization. The initial WD models adopted are the same as \cite{2019A&A...625A..87C,2019A&A...621A.100D} for the ONe-core compositions and \cite{2021A&A...646A..30A} from the rotation scenario, for the CO-core compositions.  Our CO-core models are characterized by larger He-content than ONe-core models. This is because rotation not only avoids the off-center C-ignition but also reduces shell He-burning efficiency, leaving larger amounts of unburned helium. 

Our results highlight, once again, several differences between ONe and CO core models that have great implications for asteroseismic analysis. Besides the expected differences in the core composition, 
ONe-core ultramassive WDs are significantly more crystallized than their CO counterparts at the same effective temperature. This is particularly true for the least massive models, where the differences in the crystallized region can be more than 40\% for similar mass and effective temperature, within the ZZ Ceti instability strip. 

The effects of these differences in chemical structure, derived from distinct evolutionary paths, have a measurable impact on the pulsational properties at the ZZ Ceti stage, such that they could serve as a fingerprint to discern their origins through asteroseismic analysis.

In the first place, a study of the asymptotic period spacing of the observed pulsating WD could help us to restrict the stellar mass and mass of the H-envelope by analyzing their spectroscopic determinations of log$g$ and $T_{\rm eff}$. However, due to the degeneration of this quantity with $M_{\rm WD}$, $T_{\rm eff}$, and $M_{\rm H}/M_{\rm WD}$ is not possible to uniquely determine those quantities but restrict them to a smaller set of models. 

 For models in the lower-mass range of ultra-massive WDs ($\sim 1.15 M_{\odot}$), differences in chemical stratification and crystallization degrees lead to identifiable variations in the period-spacing distribution. This provides a possible means of distinguishing the internal core composition from observed pulsation periods. However, this could be done only if a considerable number of modes are detected in the observed star to assemble the $\Delta \Pi$ vs $\Pi$ diagram. This contrasts with the most massive scenario, where the differences in the $\Delta \Pi$ vs $\Pi$ diagram between ONe- and CO- cores become less pronounced as both models reach extreme crystallization levels ($>91-99\%$) during their transit through the instability strip. 

While the asymptotic period spacing becomes nearly insensitive to the core composition in models with highly crystallized cores, detailed period-to-period fit analysis could be a better tool for examining stellar interiors. This is because the low radial-order $g$-modes have non-negligible amplitudes in the outer (fluid) layers of the star, particularly in the chemical transition zones.
The specific position and width of those chemical signatures not reached by the crystallized front imprint distinctive features in the Brunt-V\"ais\"al\"a frequency and in the mode-trapping signatures onto the theoretical pulsation spectrum.  Consequently, the precise frequencies of individual modes remain sensitive to the differences in the uncrystallized chemical profile. In this way, a full asteroseismic period-to-period analysis that matches the individual periods ($\Pi_\text{obs}$) directly to model periods ($\Pi_\text{theor}$) can help us discern the chemical structure of the target star.  We remark that the results presented here regarding the CO vs ONe distinguishability, in principle, are specific to the rotation scenario. A complete grid of models, including those resulting from the merger and mass-loss scenarios are still lacking and will be developed by us in the near future.

These new model grids, with finer steps in stellar mass and hydrogen envelope thickness, represent a substantial upgrade over previous sets and will be instrumental in interpreting the growing number of discovered pulsating ultra-massive white dwarfs.

\begin{acknowledgements}

 We acknowledge support from MINECO under the PID2023-148661NB-I00 grant and by the AGAUR/Generalitat de Catalunya grant SGR-386/2021.
\end{acknowledgements}

\bibliographystyle{aa}
\bibliography{biblio}

\begin{thebibliography}{111}
\expandafter\ifx\csname natexlab\endcsname\relax\def\natexlab#1{#1}\fi

\bibitem[{{Aerts}(2021)}]{2021RvMP...93a5001A}
{Aerts}, C. 2021, Reviews of Modern Physics, 93, 015001

\bibitem[{{Aerts} {et~al.}(2010){Aerts}, {Christensen-Dalsgaard}, \&
  {Kurtz}}]{2010aste.book.....A}
{Aerts}, C., {Christensen-Dalsgaard}, J., \& {Kurtz}, D.~W. 2010,
  {Asteroseismology}

\bibitem[{{Althaus} {et~al.}(2015){Althaus}, {Camisassa}, {Miller Bertolami},
  {C{\'o}rsico}, \& {Garc{\'{\i}}a-Berro}}]{2015A&A...576A...9A}
{Althaus}, L.~G., {Camisassa}, M.~E., {Miller Bertolami}, M.~M., {C{\'o}rsico},
  A.~H., \& {Garc{\'{\i}}a-Berro}, E. 2015, \aap, 576, A9

\bibitem[{{Althaus} {et~al.}(2022){Althaus}, {Camisassa}, {Torres}, {Battich},
  {C{\'o}rsico}, {Rebassa-Mansergas}, \& {Raddi}}]{2022A&A...668A..58A}
{Althaus}, L.~G., {Camisassa}, M.~E., {Torres}, S., {et~al.} 2022, \aap, 668,
  A58

\bibitem[{{Althaus} \& {C{\'o}rsico}(2022)}]{2022A&A...663A.167A}
{Althaus}, L.~G. \& {C{\'o}rsico}, A.~H. 2022, \aap, 663, A167

\bibitem[{{Althaus} {et~al.}(2023){Althaus}, {C{\'o}rsico}, {Camisassa},
  {Torres}, {Gil-Pons}, {Rebassa-Mansergas}, \& {Raddi}}]{2023MNRAS.523.4492A}
{Althaus}, L.~G., {C{\'o}rsico}, A.~H., {Camisassa}, M.~E., {et~al.} 2023,
  \mnras, 523, 4492

\bibitem[{{Althaus} {et~al.}(2020{\natexlab{a}}){Althaus}, {C{\'o}rsico}, \&
  {De Ger{\'o}nimo}}]{2020A&A...644A..55A}
{Althaus}, L.~G., {C{\'o}rsico}, A.~H., \& {De Ger{\'o}nimo}, F.
  2020{\natexlab{a}}, \aap, 644, A55

\bibitem[{{Althaus} {et~al.}(2010{\natexlab{a}}){Althaus}, {C{\'o}rsico},
  {Isern}, \& {Garc{\'{\i}}a-Berro}}]{2010A&ARv..18..471A}
{Althaus}, L.~G., {C{\'o}rsico}, A.~H., {Isern}, J., \& {Garc{\'{\i}}a-Berro},
  E. 2010{\natexlab{a}}, \aapr, 18, 471

\bibitem[{{Althaus} {et~al.}(2020{\natexlab{b}}){Althaus}, {C{\'o}rsico},
  {Uzundag}, {Vu{\v{c}}kovi{\'c}}, {Baran}, {Bell}, {Camisassa}, {Calcaferro},
  {De Ger{\'o}nimo}, {Kepler}, \& {Silvotti}}]{2020A&A...633A..20A}
{Althaus}, L.~G., {C{\'o}rsico}, A.~H., {Uzundag}, M., {et~al.}
  2020{\natexlab{b}}, \aap, 633, A20

\bibitem[{{Althaus} {et~al.}(2010{\natexlab{b}}){Althaus}, {Garc{\'\i}a-Berro},
  {Renedo}, {Isern}, {C{\'o}rsico}, \& {Rohrmann}}]{2010ApJ...719..612A}
{Althaus}, L.~G., {Garc{\'\i}a-Berro}, E., {Renedo}, I., {et~al.}
  2010{\natexlab{b}}, \apj, 719, 612

\bibitem[{{Althaus} {et~al.}(2021){Althaus}, {Gil-Pons}, {C{\'o}rsico}, {Miller
  Bertolami}, {De Ger{\'o}nimo}, {Camisassa}, {Torres}, {Gutierrez}, \&
  {Rebassa-Mansergas}}]{2021A&A...646A..30A}
{Althaus}, L.~G., {Gil-Pons}, P., {C{\'o}rsico}, A.~H., {et~al.} 2021, \aap,
  646, A30

\bibitem[{{Althaus} {et~al.}(2013){Althaus}, {Miller Bertolami}, \&
  {C{\'o}rsico}}]{2013A&A...557A..19A}
{Althaus}, L.~G., {Miller Bertolami}, M.~M., \& {C{\'o}rsico}, A.~H. 2013,
  \aap, 557, A19

\bibitem[{{Althaus} {et~al.}(2003){Althaus}, {Serenelli}, {C{\'o}rsico}, \&
  {Montgomery}}]{2003A&A...404..593A}
{Althaus}, L.~G., {Serenelli}, A.~M., {C{\'o}rsico}, A.~H., \& {Montgomery},
  M.~H. 2003, \aap, 404, 593

\bibitem[{{Althaus} {et~al.}(2005){Althaus}, {Serenelli}, {Panei},
  {C{\'o}rsico}, {Garc{\'{\i}}a-Berro}, \&
  {Sc{\'o}ccola}}]{2005A&A...435..631A}
{Althaus}, L.~G., {Serenelli}, A.~M., {Panei}, J.~A., {et~al.} 2005, \aap, 435,
  631

\bibitem[{{Arseneau} {et~al.}(2026){Arseneau}, {Hermes}, {Chandra}, {Raddi},
  {Camisassa}, {Rebassa-Mansergas}, \& {Torres}}]{2026ApJ..1006..217A}
{Arseneau}, S.~M., {Hermes}, J.~J., {Chandra}, V., {et~al.} 2026, \apj, 1006,
  217

\bibitem[{{Baglin} {et~al.}(2009){Baglin}, {Auvergne}, {Barge}, {Deleuil},
  {Michel}, \& {CoRoT Exoplanet Science Team}}]{2009IAUS..253...71B}
{Baglin}, A., {Auvergne}, M., {Barge}, P., {et~al.} 2009, in IAU Symposium,
  Vol. 253, Transiting Planets, ed. F.~{Pont}, D.~{Sasselov}, \& M.~J.
  {Holman}, 71--81

\bibitem[{{Bauer} {et~al.}(2020){Bauer}, {Schwab}, {Bildsten}, \&
  {Cheng}}]{2020ApJ...902...93B}
{Bauer}, E.~B., {Schwab}, J., {Bildsten}, L., \& {Cheng}, S. 2020, \apj, 902,
  93

\bibitem[{{B{\'e}dard} {et~al.}(2024){B{\'e}dard}, {Blouin}, \&
  {Cheng}}]{2024Natur.627..286B}
{B{\'e}dard}, A., {Blouin}, S., \& {Cheng}, S. 2024, \nat, 627, 286

\bibitem[{{Beznogov} \& {Yakovlev}(2013)}]{2013PhRvL.111p1101B}
{Beznogov}, M.~V. \& {Yakovlev}, D.~G. 2013, \prl, 111, 161101

\bibitem[{{Blouin} {et~al.}(2021){Blouin}, {Daligault}, \&
  {Saumon}}]{2021ApJ...911L...5B}
{Blouin}, S., {Daligault}, J., \& {Saumon}, D. 2021, \apjl, 911, L5

\bibitem[{{Bogn{\'a}r} {et~al.}(2026){Bogn{\'a}r}, {Uzundag}, {De
  Ger{\'o}nimo}, {C{\'o}rsico}, {Munday}, {S{\'o}dor}, \&
  {Barber}}]{2026A&A...707A..47B}
{Bogn{\'a}r}, Z., {Uzundag}, M., {De Ger{\'o}nimo}, F.~C., {et~al.} 2026, \aap,
  707, A47

\bibitem[{{Borucki} {et~al.}(2010){Borucki}, {Koch}, {Basri}, {Batalha},
  {Brown}, {Caldwell}, {Caldwell}, {Christensen-Dalsgaard}, {Cochran},
  {DeVore}, {Dunham}, {Dupree}, {Gautier}, {Geary}, {Gilliland}, {Gould},
  {Howell}, {Jenkins}, {Kondo}, {Latham}, {Marcy}, {Meibom}, {Kjeldsen},
  {Lissauer}, {Monet}, {Morrison}, {Sasselov}, {Tarter}, {Boss}, {Brownlee},
  {Owen}, {Buzasi}, {Charbonneau}, {Doyle}, {Fortney}, {Ford}, {Holman},
  {Seager}, {Steffen}, {Welsh}, {Rowe}, {Anderson}, {Buchhave}, {Ciardi},
  {Walkowicz}, {Sherry}, {Horch}, {Isaacson}, {Everett}, {Fischer}, {Torres},
  {Johnson}, {Endl}, {MacQueen}, {Bryson}, {Dotson}, {Haas}, {Kolodziejczak},
  {Van Cleve}, {Chandrasekaran}, {Twicken}, {Quintana}, {Clarke}, {Allen},
  {Li}, {Wu}, {Tenenbaum}, {Verner}, {Bruhweiler}, {Barnes}, \&
  {Prsa}}]{2010Sci...327..977B}
{Borucki}, W.~J., {Koch}, D., {Basri}, G., {et~al.} 2010, Science, 327, 977

\bibitem[{{Brassard} \& {Fontaine}(2005)}]{2005ApJ...622..572B}
{Brassard}, P. \& {Fontaine}, G. 2005, \apj, 622, 572

\bibitem[{{Brassard} {et~al.}(1991){Brassard}, {Fontaine}, {Wesemael},
  {Kawaler}, \& {Tassoul}}]{1991ApJ...367..601B}
{Brassard}, P., {Fontaine}, G., {Wesemael}, F., {Kawaler}, S.~D., \& {Tassoul},
  M. 1991, \apj, 367, 601

\bibitem[{{Caliskan} {et~al.}(2025){Caliskan}, {Uzundag}, {Kilic}, {De
  Ger{\'o}nimo}, {Moss}, {C{\'o}rsico}, {Parsons}, {Pelisoli}, {Jewett},
  {Rebassa-Mansergas}, {Brown}, {Dhillon}, \& {Bergeron}}]{2025ApJ...988...32C}
{Caliskan}, O., {Uzundag}, M., {Kilic}, M., {et~al.} 2025, \apj, 988, 32

\bibitem[{{Camisassa} {et~al.}(2019){Camisassa}, {Althaus}, {C{\'o}rsico}, {De
  Ger{\'o}nimo}, {Miller Bertolami}, {Novarino}, {Rohrmann}, {Wachlin}, \&
  {Garc{\'\i}a-Berro}}]{2019A&A...625A..87C}
{Camisassa}, M.~E., {Althaus}, L.~G., {C{\'o}rsico}, A.~H., {et~al.} 2019,
  \aap, 625, A87

\bibitem[{{Camisassa} {et~al.}(2022){Camisassa}, {Althaus}, {Koester},
  {Torres}, {Gil-Pons}, \& {C{\'o}rsico}}]{2022MNRAS.511.5198C}
{Camisassa}, M.~E., {Althaus}, L.~G., {Koester}, D., {et~al.} 2022, \mnras,
  511, 5198

\bibitem[{{Camisassa} {et~al.}(2017){Camisassa}, {Althaus}, {Rohrmann},
  {Garc{\'\i}a-Berro}, {Torres}, {C{\'o}rsico}, \&
  {Wachlin}}]{2017ApJ...839...11C}
{Camisassa}, M.~E., {Althaus}, L.~G., {Rohrmann}, R.~D., {et~al.} 2017, \apj,
  839, 11

\bibitem[{{Camisassa} {et~al.}(2021){Camisassa}, {Althaus}, {Torres},
  {C{\'o}rsico}, {Rebassa-Mansergas}, {Tremblay}, {Cheng}, \&
  {Raddi}}]{2021A&A...649L...7C}
{Camisassa}, M.~E., {Althaus}, L.~G., {Torres}, S., {et~al.} 2021, \aap, 649,
  L7

\bibitem[{{Campbell} \& {Lattanzio}(2008)}]{2008A&A...490..769C}
{Campbell}, S.~W. \& {Lattanzio}, J.~C. 2008, \aap, 490, 769

\bibitem[{{Cassisi} {et~al.}(2007){Cassisi}, {Potekhin}, {Pietrinferni},
  {Catelan}, \& {Salaris}}]{2007ApJ...661.1094C}
{Cassisi}, S., {Potekhin}, A.~Y., {Pietrinferni}, A., {Catelan}, M., \&
  {Salaris}, M. 2007, \apj, 661, 1094

\bibitem[{{Castellani} {et~al.}(1985){Castellani}, {Chieffi}, {Pulone}, \&
  {Tornambe}}]{1985ApJ...294L..31C}
{Castellani}, V., {Chieffi}, A., {Pulone}, L., \& {Tornambe}, A. 1985, \apjl,
  294, L31

\bibitem[{{Catelan} \& {Smith}(2015)}]{2015pust.book.....C}
{Catelan}, M. \& {Smith}, H.~A. 2015, {Pulsating Stars}

\bibitem[{{Chang} {et~al.}(2010){Chang}, {Bildsten}, \&
  {Arras}}]{2010ApJ...723..719C}
{Chang}, P., {Bildsten}, L., \& {Arras}, P. 2010, \apj, 723, 719

\bibitem[{{Cheng} {et~al.}(2019){Cheng}, {Cummings}, \&
  {M{\'e}nard}}]{2019ApJ...886..100C}
{Cheng}, S., {Cummings}, J.~D., \& {M{\'e}nard}, B. 2019, \apj, 886, 100

\bibitem[{{Christensen-Dalsgaard} {et~al.}(2020){Christensen-Dalsgaard}, {Silva
  Aguirre}, {Cassisi}, {Miller Bertolami}, {Serenelli}, {Stello}, {Weiss},
  {Angelou}, {Jiang}, {Lebreton}, {Spada}, {Bellinger}, {Deheuvels},
  {Ouazzani}, {Pietrinferni}, {Mosumgaard}, {Townsend}, {Battich}, {Bossini},
  {Constantino}, {Eggenberger}, {Hekker}, {Mazumdar}, {Miglio}, {Nielsen}, \&
  {Salaris}}]{2020A&A...635A.165C}
{Christensen-Dalsgaard}, J., {Silva Aguirre}, V., {Cassisi}, S., {et~al.} 2020,
  \aap, 635, A165

\bibitem[{{Constantino} {et~al.}(2016){Constantino}, {Campbell}, {Lattanzio},
  \& {van Duijneveldt}}]{2016MNRAS.456.3866C}
{Constantino}, T., {Campbell}, S.~W., {Lattanzio}, J.~C., \& {van Duijneveldt},
  A. 2016, \mnras, 456, 3866

\bibitem[{{C{\'o}rsico} \& {Althaus}(2006)}]{2006A&A...454..863C}
{C{\'o}rsico}, A.~H. \& {Althaus}, L.~G. 2006, \aap, 454, 863

\bibitem[{{C{\'o}rsico} \& {Althaus}(2024)}]{2024ApJ...964...30C}
{C{\'o}rsico}, A.~H. \& {Althaus}, L.~G. 2024, \apj, 964, 30

\bibitem[{{C{\'o}rsico} {et~al.}(2019{\natexlab{a}}){C{\'o}rsico}, {Althaus},
  {Miller Bertolami}, \& {Kepler}}]{2019A&ARv..27....7C}
{C{\'o}rsico}, A.~H., {Althaus}, L.~G., {Miller Bertolami}, M.~M., \& {Kepler},
  S.~O. 2019{\natexlab{a}}, \aapr, 27, 7

\bibitem[{{C{\'o}rsico} {et~al.}(2005){C{\'o}rsico}, {Althaus}, {Montgomery},
  {Garc{\'\i}a-Berro}, \& {Isern}}]{2005A&A...429..277C}
{C{\'o}rsico}, A.~H., {Althaus}, L.~G., {Montgomery}, M.~H.,
  {Garc{\'\i}a-Berro}, E., \& {Isern}, J. 2005, \aap, 429, 277

\bibitem[{{C{\'o}rsico} {et~al.}(2023){C{\'o}rsico}, {Boston}, {Althaus},
  {Kilic}, {Kepler}, {Camisassa}, \& {Torres}}]{2023MNRAS.524.5929C}
{C{\'o}rsico}, A.~H., {Boston}, S.~R., {Althaus}, L.~G., {et~al.} 2023, \mnras,
  524, 5929

\bibitem[{{C{\'o}rsico} {et~al.}(2019{\natexlab{b}}){C{\'o}rsico}, {De
  Ger{\'o}nimo}, {Camisassa}, \& {Althaus}}]{2019A&A...632A.119C}
{C{\'o}rsico}, A.~H., {De Ger{\'o}nimo}, F.~C., {Camisassa}, M.~E., \&
  {Althaus}, L.~G. 2019{\natexlab{b}}, \aap, 632, A119

\bibitem[{{C{\'o}rsico} {et~al.}(2004){C{\'o}rsico}, {Garc{\'{\i}}a-Berro},
  {Althaus}, \& {Isern}}]{2004A&A...427..923C}
{C{\'o}rsico}, A.~H., {Garc{\'{\i}}a-Berro}, E., {Althaus}, L.~G., \& {Isern},
  J. 2004, \aap, 427, 923

\bibitem[{{Cox}(1980)}]{1980tsp..book.....C}
{Cox}, J.~P. 1980, {Theory of Stellar Pulsation. (PSA-2), Volume 2}, Vol.~2

\bibitem[{{Curd} {et~al.}(2017){Curd}, {Gianninas}, {Bell}, {Kilic}, {Romero},
  {Allende Prieto}, {Winget}, \& {Winget}}]{2017MNRAS.468..239C}
{Curd}, B., {Gianninas}, A., {Bell}, K.~J., {et~al.} 2017, \mnras, 468, 239

\bibitem[{{De Ger{\'o}nimo} {et~al.}(2019){De Ger{\'o}nimo}, {C{\'o}rsico},
  {Althaus}, {Wachlin}, \& {Camisassa}}]{2019A&A...621A.100D}
{De Ger{\'o}nimo}, F.~C., {C{\'o}rsico}, A.~H., {Althaus}, L.~G., {Wachlin},
  F.~C., \& {Camisassa}, M.~E. 2019, \aap, 621, A100

\bibitem[{{De Ger{\'o}nimo} {et~al.}(2024){De Ger{\'o}nimo}, {Miller
  Bertolami}, {Battich}, {Tang}, {Catelan}, {C{\'o}rsico}, {Li}, {Fang}, \&
  {Althaus}}]{2024ApJ...975..259D}
{De Ger{\'o}nimo}, F.~C., {Miller Bertolami}, M.~M., {Battich}, T., {et~al.}
  2024, \apj, 975, 259

\bibitem[{{De Ger{\'o}nimo} {et~al.}(2022){De Ger{\'o}nimo}, {Miller
  Bertolami}, {Plaza}, \& {Catelan}}]{2022A&A...659A.150D}
{De Ger{\'o}nimo}, F.~C., {Miller Bertolami}, M.~M., {Plaza}, F., \& {Catelan},
  M. 2022, \aap, 659, A150

\bibitem[{{De Ger{\'o}nimo} {et~al.}(2025){De Ger{\'o}nimo}, {Uzundag},
  {Rebassa-Mansergas}, {Brown}, {Kilic}, {C{\'o}rsico}, {Jewett}, \&
  {Moss}}]{2025ApJ...980L...9D}
{De Ger{\'o}nimo}, F.~C., {Uzundag}, M., {Rebassa-Mansergas}, A., {et~al.}
  2025, \apjl, 980, L9

\bibitem[{{Denissenkov} {et~al.}(2013){Denissenkov}, {Herwig}, {Truran}, \&
  {Paxton}}]{2013ApJ...772...37D}
{Denissenkov}, P.~A., {Herwig}, F., {Truran}, J.~W., \& {Paxton}, B. 2013,
  \apj, 772, 37

\bibitem[{{Doherty} {et~al.}(2017){Doherty}, {Gil-Pons}, {Siess}, \&
  {Lattanzio}}]{2017PASA...34...56D}
{Doherty}, C.~L., {Gil-Pons}, P., {Siess}, L., \& {Lattanzio}, J.~C. 2017,
  \pasa, 34, e056

\bibitem[{{Doherty} {et~al.}(2015){Doherty}, {Gil-Pons}, {Siess}, {Lattanzio},
  \& {Lau}}]{2015MNRAS.446.2599D}
{Doherty}, C.~L., {Gil-Pons}, P., {Siess}, L., {Lattanzio}, J.~C., \& {Lau}, H.
  H.~B. 2015, \mnras, 446, 2599

\bibitem[{{Dominguez} {et~al.}(1996){Dominguez}, {Straniero}, {Tornambe}, \&
  {Isern}}]{1996ApJ...472..783D}
{Dominguez}, I., {Straniero}, O., {Tornambe}, A., \& {Isern}, J. 1996, \apj,
  472, 783

\bibitem[{{Ekstr{\"o}m} {et~al.}(2012){Ekstr{\"o}m}, {Georgy}, {Eggenberger},
  {Meynet}, {Mowlavi}, {Wyttenbach}, {Granada}, {Decressin}, {Hirschi},
  {Frischknecht}, {Charbonnel}, \& {Maeder}}]{2012A&A...537A.146E}
{Ekstr{\"o}m}, S., {Georgy}, C., {Eggenberger}, P., {et~al.} 2012, \aap, 537,
  A146

\bibitem[{{Ferguson} {et~al.}(2005){Ferguson}, {Alexander}, {Allard}, {Barman},
  {Bodnarik}, {Hauschildt}, {Heffner-Wong}, \& {Tamanai}}]{2005ApJ...623..585F}
{Ferguson}, J.~W., {Alexander}, D.~R., {Allard}, F., {et~al.} 2005, \apj, 623,
  585

\bibitem[{{Ferrario} {et~al.}(2015){Ferrario}, {de Martino}, \&
  {G{\"a}nsicke}}]{2015SSRv..191..111F}
{Ferrario}, L., {de Martino}, D., \& {G{\"a}nsicke}, B.~T. 2015, \ssr, 191, 111

\bibitem[{{Fontaine} \& {Brassard}(2008)}]{2008PASP..120.1043F}
{Fontaine}, G. \& {Brassard}, P. 2008, \pasp, 120, 1043

\bibitem[{{Frost} \& {Lattanzio}(1996)}]{1996ApJ...473..383F}
{Frost}, C.~A. \& {Lattanzio}, J.~C. 1996, \apj, 473, 383

\bibitem[{{Garc{\'{\i}}a-Berro} {et~al.}(1988){Garc{\'{\i}}a-Berro}, {Hernanz},
  {Isern}, \& {Mochkovitch}}]{1988Natur.333..642G}
{Garc{\'{\i}}a-Berro}, E., {Hernanz}, M., {Isern}, J., \& {Mochkovitch}, R.
  1988, \nat, 333, 642

\bibitem[{{Garcia-Berro} {et~al.}(1988){Garcia-Berro}, {Hernanz},
  {Mochkovitch}, \& {Isern}}]{1988A&A...193..141G}
{Garcia-Berro}, E., {Hernanz}, M., {Mochkovitch}, R., \& {Isern}, J. 1988,
  \aap, 193, 141

\bibitem[{{Garcia-Berro} \& {Iben}(1994)}]{1994ApJ...434..306G}
{Garcia-Berro}, E. \& {Iben}, I. 1994, \apj, 434, 306

\bibitem[{{Gil-Pons} {et~al.}(2018){Gil-Pons}, {Doherty}, {Guti{\'e}rrez},
  {Siess}, {Campbell}, {Lau}, \& {Lattanzio}}]{2018PASA...35...38G}
{Gil-Pons}, P., {Doherty}, C.~L., {Guti{\'e}rrez}, J.~L., {et~al.} 2018, \pasa,
  35, e038

\bibitem[{{Gil-Pons} {et~al.}(2013){Gil-Pons}, {Doherty}, {Lau}, {Campbell},
  {Suda}, {Guilani}, {Guti{\'e}rrez}, \& {Lattanzio}}]{2013A&A...557A.106G}
{Gil-Pons}, P., {Doherty}, C.~L., {Lau}, H., {et~al.} 2013, \aap, 557, A106

\bibitem[{{Haft} {et~al.}(1994){Haft}, {Raffelt}, \&
  {Weiss}}]{1994ApJ...425..222H}
{Haft}, M., {Raffelt}, G., \& {Weiss}, A. 1994, \apj, 425, 222

\bibitem[{{Hermes} {et~al.}(2013){Hermes}, {Kepler}, {Castanheira},
  {Gianninas}, {Winget}, {Montgomery}, {Brown}, \&
  {Harrold}}]{2013ApJ...771L...2H}
{Hermes}, J.~J., {Kepler}, S.~O., {Castanheira}, B.~G., {et~al.} 2013, \apjl,
  771, L2

\bibitem[{{Horowitz} {et~al.}(2010){Horowitz}, {Schneider}, \&
  {Berry}}]{2010PhRvL.104w1101H}
{Horowitz}, C.~J., {Schneider}, A.~S., \& {Berry}, D.~K. 2010, Physical Review
  Letters, 104, 231101

\bibitem[{{Howell} {et~al.}(2014){Howell}, {Sobeck}, {Haas}, {Still},
  {Barclay}, {Mullally}, {Troeltzsch}, {Aigrain}, {Bryson}, {Caldwell},
  {Chaplin}, {Cochran}, {Huber}, {Marcy}, {Miglio}, {Najita}, {Smith},
  {Twicken}, \& {Fortney}}]{2014PASP..126..398H}
{Howell}, S.~B., {Sobeck}, C., {Haas}, M., {et~al.} 2014, \pasp, 126, 398

\bibitem[{{Iglesias} \& {Rogers}(1996)}]{1996ApJ...464..943I}
{Iglesias}, C.~A. \& {Rogers}, F.~J. 1996, \apj, 464, 943

\bibitem[{{Isern} {et~al.}(1997){Isern}, {Mochkovitch}, {Garc{\'\i}a-Berro}, \&
  {Hernanz}}]{1997ApJ...485..308I}
{Isern}, J., {Mochkovitch}, R., {Garc{\'\i}a-Berro}, E., \& {Hernanz}, M. 1997,
  \apj, 485, 308

\bibitem[{{Istrate} {et~al.}(2016){Istrate}, {Marchant}, {Tauris}, {Langer},
  {Stancliffe}, \& {Grassitelli}}]{2016A&A...595A..35I}
{Istrate}, A.~G., {Marchant}, P., {Tauris}, T.~M., {et~al.} 2016, \aap, 595,
  A35

\bibitem[{{Itoh} {et~al.}(1996){Itoh}, {Hayashi}, {Nishikawa}, \&
  {Kohyama}}]{1996ApJS..102..411I}
{Itoh}, N., {Hayashi}, H., {Nishikawa}, A., \& {Kohyama}, Y. 1996, ApJs, 102,
  411

\bibitem[{{Kanaan} {et~al.}(1992){Kanaan}, {Kepler}, {Giovannini}, \&
  {Diaz}}]{1992ApJ...390L..89K}
{Kanaan}, A., {Kepler}, S.~O., {Giovannini}, O., \& {Diaz}, M. 1992, \apjl,
  390, L89

\bibitem[{{Kilic} {et~al.}(2023){Kilic}, {C{\'o}rsico}, {Moss}, {Jewett}, {De
  Ger{\'o}nimo}, \& {Althaus}}]{2023MNRAS.522.2181K}
{Kilic}, M., {C{\'o}rsico}, A.~H., {Moss}, A.~G., {et~al.} 2023, \mnras, 522,
  2181

\bibitem[{{Kurtz}(2022)}]{2022ARA&A..60...31K}
{Kurtz}, D.~W. 2022, \araa, 60, 31

\bibitem[{{Lauffer} {et~al.}(2018){Lauffer}, {Romero}, \&
  {Kepler}}]{2018MNRAS.480.1547L}
{Lauffer}, G.~R., {Romero}, A.~D., \& {Kepler}, S.~O. 2018, \mnras, 480, 1547

\bibitem[{{Limongi} {et~al.}(2024){Limongi}, {Roberti}, {Chieffi}, \&
  {Nomoto}}]{2024ApJS..270...29L}
{Limongi}, M., {Roberti}, L., {Chieffi}, A., \& {Nomoto}, K. 2024, \apjs, 270,
  29

\bibitem[{{Magni} \& {Mazzitelli}(1979)}]{1979A&A....72..134M}
{Magni}, G. \& {Mazzitelli}, I. 1979, \aap, 72, 134

\bibitem[{{Maoz} {et~al.}(2014){Maoz}, {Mannucci}, \&
  {Nelemans}}]{2014ARA&A..52..107M}
{Maoz}, D., {Mannucci}, F., \& {Nelemans}, G. 2014, \araa, 52, 107

\bibitem[{{Medin} \& {Cumming}(2010)}]{2010PhRvE..81c6107M}
{Medin}, Z. \& {Cumming}, A. 2010, \pre, 81, 036107

\bibitem[{{Metcalfe} {et~al.}(2004){Metcalfe}, {Montgomery}, \&
  {Kanaan}}]{2004ApJ...605L.133M}
{Metcalfe}, T.~S., {Montgomery}, M.~H., \& {Kanaan}, A. 2004, \apjl, 605, L133

\bibitem[{{Miller Bertolami}(2016)}]{2016A&A...588A..25M}
{Miller Bertolami}, M.~M. 2016, \aap, 588, A25

\bibitem[{{Montgomery} {et~al.}(1999){Montgomery}, {Klumpe}, {Winget}, \&
  {Wood}}]{1999ApJ...525..482M}
{Montgomery}, M.~H., {Klumpe}, E.~W., {Winget}, D.~E., \& {Wood}, M.~A. 1999,
  \apj, 525, 482

\bibitem[{{Montgomery} \& {Winget}(1999)}]{1999ApJ...526..976M}
{Montgomery}, M.~H. \& {Winget}, D.~E. 1999, \apj, 526, 976

\bibitem[{{Ricker} {et~al.}(2015){Ricker}, {Winn}, {Vanderspek}, {Latham},
  {Bakos}, {Bean}, {Berta-Thompson}, {Brown}, {Buchhave}, {Butler}, {Butler},
  {Chaplin}, {Charbonneau}, {Christensen-Dalsgaard}, {Clampin}, {Deming},
  {Doty}, {De Lee}, {Dressing}, {Dunham}, {Endl}, {Fressin}, {Ge}, {Henning},
  {Holman}, {Howard}, {Ida}, {Jenkins}, {Jernigan}, {Johnson}, {Kaltenegger},
  {Kawai}, {Kjeldsen}, {Laughlin}, {Levine}, {Lin}, {Lissauer}, {MacQueen},
  {Marcy}, {McCullough}, {Morton}, {Narita}, {Paegert}, {Palle}, {Pepe},
  {Pepper}, {Quirrenbach}, {Rinehart}, {Sasselov}, {Sato}, {Seager},
  {Sozzetti}, {Stassun}, {Sullivan}, {Szentgyorgyi}, {Torres}, {Udry}, \&
  {Villasenor}}]{2015JATIS...1a4003R}
{Ricker}, G.~R., {Winn}, J.~N., {Vanderspek}, R., {et~al.} 2015, Journal of
  Astronomical Telescopes, Instruments, and Systems, 1, 014003

\bibitem[{{Ritossa} {et~al.}(1996){Ritossa}, {Garc{\'\i}a-Berro}, \&
  {Iben}}]{1996ApJ...460..489R}
{Ritossa}, C., {Garc{\'\i}a-Berro}, E., \& {Iben}, Jr., I. 1996, \apj, 460, 489

\bibitem[{{Rohrmann}(2018)}]{2018MNRAS.473..457R}
{Rohrmann}, R.~D. 2018, \mnras, 473, 457

\bibitem[{{Rohrmann} {et~al.}(2012){Rohrmann}, {Althaus},
  {Garc{\'{\i}}a-Berro}, {C{\'o}rsico}, \& {Miller
  Bertolami}}]{2012A&A...546A.119R}
{Rohrmann}, R.~D., {Althaus}, L.~G., {Garc{\'{\i}}a-Berro}, E., {C{\'o}rsico},
  A.~H., \& {Miller Bertolami}, M.~M. 2012, \aap, 546, A119

\bibitem[{{Romero} {et~al.}(2013){Romero}, {Kepler}, {C{\'o}rsico}, {Althaus},
  \& {Fraga}}]{2013ApJ...779...58R}
{Romero}, A.~D., {Kepler}, S.~O., {C{\'o}rsico}, A.~H., {Althaus}, L.~G., \&
  {Fraga}, L. 2013, \apj, 779, 58

\bibitem[{{Rowan} {et~al.}(2019){Rowan}, {Tucker}, {Shappee}, \&
  {Hermes}}]{2019MNRAS.486.4574R}
{Rowan}, D.~M., {Tucker}, M.~A., {Shappee}, B.~J., \& {Hermes}, J.~J. 2019,
  \mnras, 486, 4574

\bibitem[{{Salaris} {et~al.}(2013){Salaris}, {Althaus}, \&
  {Garc{\'\i}a-Berro}}]{2013A&A...555A..96S}
{Salaris}, M., {Althaus}, L.~G., \& {Garc{\'\i}a-Berro}, E. 2013, \aap, 555,
  A96

\bibitem[{{Salaris} {et~al.}(1997){Salaris}, {Dom{\'\i}nguez},
  {Garc{\'\i}a-Berro}, {Hernanz}, {Isern}, \&
  {Mochkovitch}}]{1997ApJ...486..413S}
{Salaris}, M., {Dom{\'\i}nguez}, I., {Garc{\'\i}a-Berro}, E., {et~al.} 1997,
  \apj, 486, 413

\bibitem[{{Saumon} {et~al.}(2022){Saumon}, {Blouin}, \&
  {Tremblay}}]{2022PhR...988....1S}
{Saumon}, D., {Blouin}, S., \& {Tremblay}, P.-E. 2022, \physrep, 988, 1

\bibitem[{{Schwab}(2021)}]{2021ApJ...906...53S}
{Schwab}, J. 2021, \apj, 906, 53

\bibitem[{{Segretain} {et~al.}(1994){Segretain}, {Chabrier}, {Hernanz},
  {Garcia-Berro}, {Isern}, \& {Mochkovitch}}]{1994ApJ...434..641S}
{Segretain}, L., {Chabrier}, G., {Hernanz}, M., {et~al.} 1994, \apj, 434, 641

\bibitem[{{Siess}(2006)}]{2006A&A...448..717S}
{Siess}, L. 2006, \aap, 448, 717

\bibitem[{{Siess}(2010)}]{2010A&A...512A..10S}
{Siess}, L. 2010, \aap, 512, A10

\bibitem[{{Silva Aguirre} {et~al.}(2020){Silva Aguirre},
  {Christensen-Dalsgaard}, {Cassisi}, {Miller Bertolami}, {Serenelli},
  {Stello}, {Weiss}, {Angelou}, {Jiang}, {Lebreton}, {Spada}, {Bellinger},
  {Deheuvels}, {Ouazzani}, {Pietrinferni}, {Mosumgaard}, {Townsend}, {Battich},
  {Bossini}, {Constantino}, {Eggenberger}, {Hekker}, {Mazumdar}, {Miglio},
  {Nielsen}, \& {Salaris}}]{2020A&A...635A.164S}
{Silva Aguirre}, V., {Christensen-Dalsgaard}, J., {Cassisi}, S., {et~al.} 2020,
  \aap, 635, A164

\bibitem[{{Tassoul} {et~al.}(1990){Tassoul}, {Fontaine}, \&
  {Winget}}]{1990ApJS...72..335T}
{Tassoul}, M., {Fontaine}, G., \& {Winget}, D.~E. 1990, ApJs, 72, 335

\bibitem[{{Temmink} {et~al.}(2020){Temmink}, {Toonen}, {Zapartas}, {Justham},
  \& {G{\"a}nsicke}}]{2020A&A...636A..31T}
{Temmink}, K.~D., {Toonen}, S., {Zapartas}, E., {Justham}, S., \&
  {G{\"a}nsicke}, B.~T. 2020, \aap, 636, A31

\bibitem[{{Tremblay} {et~al.}(2019){Tremblay}, {Fontaine}, {Fusillo}, {Dunlap},
  {G{\"a}nsicke}, {Hollands}, {Hermes}, {Marsh}, {Cukanovaite}, \&
  {Cunningham}}]{2019Natur.565..202T}
{Tremblay}, P.-E., {Fontaine}, G., {Fusillo}, N.~P.~G., {et~al.} 2019, \nat,
  565, 202

\bibitem[{{Unno} {et~al.}(1989){Unno}, {Osaki}, {Ando}, {Saio}, \&
  {Shibahashi}}]{1989nos..book.....U}
{Unno}, W., {Osaki}, Y., {Ando}, H., {Saio}, H., \& {Shibahashi}, H. 1989,
  {Nonradial oscillations of stars}

\bibitem[{{Uzundag} {et~al.}(2023){Uzundag}, {De Ger{\'o}nimo}, {C{\'o}rsico},
  {Silvotti}, {Bradley}, {Montgomery}, {Catelan}, {Toloza}, {Bell}, {Kepler},
  {Althaus}, {Kleinman}, {Kilic}, {Mullally}, {G{\"a}nsicke}, {B{\k{a}}kowska},
  {Barber}, \& {Nitta}}]{2023MNRAS.526.2846U}
{Uzundag}, M., {De Ger{\'o}nimo}, F.~C., {C{\'o}rsico}, A.~H., {et~al.} 2023,
  \mnras, 526, 2846

\bibitem[{{van Horn}(1968)}]{1968ApJ...151..227V}
{van Horn}, H.~M. 1968, \apj, 151, 227

\bibitem[{{Vincent} {et~al.}(2020){Vincent}, {Bergeron}, \&
  {Lafreni{\`e}re}}]{2020AJ....160..252V}
{Vincent}, O., {Bergeron}, P., \& {Lafreni{\`e}re}, D. 2020, \aj, 160, 252

\bibitem[{{Wagstaff} {et~al.}(2020){Wagstaff}, {Miller Bertolami}, \&
  {Weiss}}]{2020MNRAS.493.4748W}
{Wagstaff}, G., {Miller Bertolami}, M.~M., \& {Weiss}, A. 2020, \mnras, 493,
  4748

\bibitem[{{Winget} \& {Kepler}(2008)}]{2008ARA&A..46..157W}
{Winget}, D.~E. \& {Kepler}, S.~O. 2008, \araa, 46, 157

\bibitem[{{Winget} {et~al.}(2009){Winget}, {Kepler}, {Campos}, {Montgomery},
  {Girardi}, {Bergeron}, \& {Williams}}]{2009ApJ...693L...6W}
{Winget}, D.~E., {Kepler}, S.~O., {Campos}, F., {et~al.} 2009, \apjl, 693, L6

\bibitem[{{Wood} \& {Faulkner}(1987)}]{1987PASA....7...75W}
{Wood}, P.~R. \& {Faulkner}, D.~J. 1987, \pasa, 7, 75

\bibitem[{{Woosley} \& {Heger}(2015)}]{2015ApJ...810...34W}
{Woosley}, S.~E. \& {Heger}, A. 2015, \apj, 810, 34

\bibitem[{{Wu} {et~al.}(2022){Wu}, {Xiong}, \& {Wang}}]{2022MNRAS.512.2972W}
{Wu}, C., {Xiong}, H., \& {Wang}, X. 2022, \mnras, 512, 2972

\end{thebibliography}

\end{document}